\documentclass[11pt]{article}

\usepackage[margin=1in]{geometry}
\usepackage{amsmath,amssymb,amsthm,mathtools}
\usepackage{xcolor}
\usepackage[colorlinks=true,linkcolor=blue,citecolor=blue,urlcolor=blue]{hyperref}

\newtheorem{theorem}{Theorem}[section]
\newtheorem{lemma}[theorem]{Lemma}
\newtheorem{corollary}[theorem]{Corollary}
\theoremstyle{definition}
\newtheorem{definition}[theorem]{Definition}
\theoremstyle{remark}
\newtheorem{remark}[theorem]{Remark}
\theoremstyle{plain}

\newcommand{\E}{\mathbb E}
\newcommand{\Prob}{\mathbb P}
\newcommand{\OPT}{\operatorname{OPT}}
\newcommand{\ALG}{\operatorname{ALG}}
\newcommand{\Ber}{\operatorname{Ber}}
\newcommand{\BPS}{\mathrm{BPS}}
\let\FIB\BPS
\newcommand{\Jc}{\mathcal J}
\newcommand{\Haz}{\mathcal H}
\newcommand{\Vbd}{\bar v}

\newcommand{\Gopt}{\Gamma^{\mathrm{opt}}}
\newcommand{\gapc}{\varepsilon_{\mathrm{gap}}}
\newcommand{\clp}{\theta}
\newcommand{\binix}{\kappa}
\newcommand{\regct}{\nu}
\newcommand{\rate}{\varphi}

\title{Prophet Secretary with One Special Item}
\author{
  \begin{tabular}[b]{@{}c@{\hspace{2em}}c@{\hspace{2em}}c@{}}
    Shi Li & Zihao Liang & Jia Ye\\[-0.08em]
    \footnotesize\ttfamily \href{mailto:shili@nju.edu.cn}{\textcolor{black}{shili@nju.edu.cn}} &
    \footnotesize\ttfamily \href{mailto:zhliang@smail.nju.edu.cn}{\textcolor{black}{zhliang@smail.nju.edu.cn}} &
    \footnotesize\ttfamily \href{mailto:jiaye@smail.nju.edu.cn}{\textcolor{black}{jiaye@smail.nju.edu.cn}}
  \end{tabular}\\[0.65em]
  \normalsize School of Computer Science, Nanjing University, China
}
\hypersetup{pdfauthor={Shi Li, Zihao Liang, Jia Ye}}
\date{}

\begin{document}
\maketitle

\begin{abstract}
We study the prophet secretary problem with \(n\) i.i.d.\ ordinary items and
one special item with a known deterministic value, all arriving in uniformly
random order.  This model differs from the i.i.d.\ setting by a single item,
yet the strongest known upper bounds for prophet secretary come from
instances of this form.

For the bounded sparse regime, where ordinary values are bounded and exceed
the special value with probability \(O(1/n)\), we give an explicit
single-threshold policy with competitive ratio \(\Gamma-O(1/n)\), where
\(\Gamma\approx0.7222818\).  Its analysis reduces, through a Bernoulli
representation of the ordinary items, to a scalar inequality that we verify
with computer assistance.

Assuming only a positive finite expected maximum, we determine the optimal
asymptotic competitive ratio \(\Gopt\) of the model.  Using LP duality, we
show that two-threshold policies attain \(\Gopt-o(1)\) uniformly over all
inputs, and hard instances show that no online algorithm does better.  We
characterize \(\Gopt\) by a variational formula, and computer-assisted bounds
give \(\Gopt\approx0.72263538\).  Since the hard instances are prophet
secretary instances, \(\Gopt\) also bounds the competitive ratio for prophet
secretary, and this upper bound lies below the earlier bound of
\(0.7235\).

\end{abstract}

\section{Introduction}
\label{sec:introduction}

The prophet inequality is a classic model of online
decision-making under uncertainty, originating in the work of Krengel and
Sucheston~\cite{krengel1977semiamarts}.
Items with independent nonnegative random values, whose distributions
are known in advance, are revealed one at a time.  After observing the
current item, an online algorithm must either accept it and stop, or reject
it irrevocably and continue; it may accept at most one item.  Its expected
reward is compared with the expected maximum, which a prophet who knows every
realization in advance would obtain, and the worst-case ratio of the two is
its competitive ratio.
When the items arrive in a fixed order, the best
possible competitive ratio is \(1/2\), and Samuel-Cahn showed that a single
threshold attains it~\cite{samuelcahn1984comparison}.

The prophet secretary problem, introduced by Esfandiari et
al.~\cite{esfandiari2017prophet}, replaces the fixed arrival order by a
uniformly random permutation.  In the standard, \emph{order-unaware} model,
the algorithm does not know the realized order in advance: when an item
arrives, it observes the item's identity and value, and must decide on the
item before seeing which items come next.  
Esfandiari et al.\ gave a \((1-1/e)\)-competitive algorithm.
Subsequent work improved the guarantee to \(0.688\)~\cite{chen2026largest}
and to \(0.6902\)~\cite{feng2026meanonly}. Li~\cite[v2]{li2026runningmax}
raised the guarantee above \(0.70\).

When all items share one distribution, the arrival order carries no
information, and the prophet inequality and prophet secretary coincide; we
call this the \emph{i.i.d.\ model}.
Hill and Kertz characterized the optimal finite-sample
comparison constants, and Kertz identified their asymptotic limit~\cite{hillkertz1982comparisons,kertz1986complete}; the corresponding tight asymptotic competitive ratio is approximately
\(0.745\)~\cite{correa2021thresholds}.  In contrast, the strongest upper-bound
constructions for prophet secretary are only one item away from the i.i.d.\
model.

We call the model with \(n\) i.i.d.\ items and one item of known
deterministic value the \emph{IID-plus-special model}.
Giambartolomei, Mallmann-Trenn, and Saona~\cite{giambartolomei2023separating}
used such an instance to prove an upper bound of \(0.7235\) for prophet
secretary.  Earlier bounds~\cite{correa2021blind,bubna2023order} also
came from instances of this form.
How much does adding just one deterministic item lower the optimal
asymptotic competitive ratio from its i.i.d.\ value of about \(0.745\)?

\paragraph{Model and results.}
We study this question in the order-unaware IID-plus-special model, in
which the common distribution of the ordinary items may vary with \(n\).  We
first give a simple explicit policy under boundedness and sparsity
assumptions, and then determine the optimal ratio without them.

Our first result is an explicit single-threshold policy.  The special
item offers a sure reward, but it can pay to wait even if each of the
\(n\) ordinary items has only an \(O(1/n)\) chance of yielding a much
larger reward.  After scaling the
special value to \(1\), assume that there are constants \(L<\infty\) and
\(H\ge1\), independent of \(n\), such that every ordinary value lies in
\([0,H]\) and exceeds \(1\) with probability at most \(L/n\); this is the
bounded sparse regime of Section~\ref{sec:constant-special-item}.  For this
regime, we construct single-threshold policies satisfying
\[
    \ALG\ge \bigl(\Gamma-O(1/n)\bigr)\OPT,
    \qquad
    \Gamma=0.72228181114,
\]
where the constant in \(O(1/n)\) depends only on \(L\) and \(H\)
(Theorem~\ref{thm:main}).  The policy's opening times are given by
a one-dimensional integral and an explicit formula
(Section~\ref{sec:fib-algorithm}).  To the stated precision, \(\Gamma\) is
the largest constant for which our scalar certificate holds
(Remark~\ref{rem:gamma-choice}).
Appendix~\ref{app:single-tight} shows that, to this precision, the guarantee
is asymptotically tight for single-threshold policies in this regime.

The \(n\) ordinary items remain interchangeable.  Relative to the
i.i.d.\ model, the online state records only one additional bit, namely
whether the special item is unseen or has been rejected.  The
single-threshold policy uses the same ordinary opening curve in both states.

For our second result, we let the ordinary opening curve depend on
this bit.  Without assuming boundedness or sparsity, we determine the
optimal asymptotic worst-case competitive ratio \(\Gopt\) of the model,
requiring only a positive finite expected maximum.  Two-threshold policies
accept an ordinary item once its quantile exceeds a time-dependent
threshold, with one threshold curve while the special item is unseen and
another after it has been rejected.  They guarantee \(\Gopt-o(1)\) uniformly
over these inputs.  Conversely, there is a sequence of instances on which the
ratio of the optimal expected online reward to the expected maximum
converges to \(\Gopt\) (Theorem~\ref{thm:tt-main}).  The constant is defined
by the variational formula \eqref{eq:tt-gamma-variational}, and computer-assisted
bounds give \(\Gopt\approx0.72263538\), slightly above \(\Gamma\).
Unlike the single-threshold policy, the two-threshold curves come from LP
duality and a limiting argument, and no closed form is known for them.  The
same hard instances give an upper bound of \(\Gopt\) for prophet secretary
(Corollary~\ref{cor:ps-upper}), improving on the earlier bound of
\(0.7235\) (Remark~\ref{rem:ps-upper-certify}).

\paragraph{Proof overview.}
Both proofs use the same Poisson model for ordinary items whose values
exceed the special value.  Let \(c\in(0,1)\) denote the probability that
no such item arrives.  In this model, these items are represented by
the points of a Poisson process on \([0,1]\times[c,1]\) with intensity
\(dt\,dq/q\), where \(t\) is the arrival time and \(q\) is the probability
that no other point has a higher rank; the special item arrives at an
independent uniform time.  The single-threshold proof reaches this model
through the finite Bernoulli-plus-special model with an explicit error
bound, and uses boundedness and sparsity to transfer the policy back to the
original items.  The two-threshold proof passes directly from the quantiles
of the original items to the Poisson model, so it needs neither assumption.

The single-threshold proof has three main parts.  First, after a vanishing downward-rounding
loss, the portion of an ordinary value above the special value is represented
as the maximum of a block of independent Bernoulli atoms.  Temporarily giving
every atom its own independent arrival time produces the Bernoulli-plus-special (BPS) model of Section~\ref{sec:coefficients}.

Second, we analyze an explicit time-based policy for the BPS model.
Each ordinary atom has an opening time determined by the probability that all
higher-priority atoms are inactive, while the special item has a separate opening
time determined by the probability that all ordinary atoms are inactive.  A
coefficient decomposition removes the numerical atom values from the central
calculation.  In the limit of small atoms, the ordinary opening curve calibrates
all ordinary coefficients at once; the special opening time is then chosen to
make the special coefficient tight.  Their compatibility reduces to a single
scalar boundary
inequality, \(\Jc(c)<0\), with \(\Jc\) defined in \eqref{eq:J}.

Third, we transfer the policy back to the original i.i.d. arrivals.  When an
ordinary item arrives, the algorithm uses private randomness to complete the
Bernoulli block conditionally on the observed rounded value.  This produces the
correct block law without using information unavailable in the original
model.  The two policies agree whenever each block contains at most one active
atom, and sparsity makes the expected loss from the remaining blocks
\(O(1/n)\).

The two-threshold proof centers on LP duality. In the Poisson
model with fixed quantile classes, inputs decompose into nonnegative value
layers,
so a policy that protects every layer guarantees the same
ratio for every value profile. We formulate these simultaneous guarantees
as an LP over mixtures of two-threshold policies.  To replace the
mixture by one policy, we add a small bonus for each arrival observed.
In the continuous-time limit, all policies with positive weight in an
optimal mixture are optimal for the same worst-case value profile chosen
by the dual.  The bonus makes the value of continuing strictly increasing
in the time remaining, so ties between stopping and continuing have
probability zero.  Thus the policies agree almost surely before stopping,
and any one of them
preserves all layer guarantees. Removing the bonus and discretization, and smoothing the
opening curves, gives common continuous two-threshold policies with
arbitrarily small loss. Comparison with the original model then establishes
the matching asymptotic lower and upper bounds at \(\Gopt\).

\paragraph{Contributions.}
The main contributions are as follows.
\begin{itemize}
    \item For the bounded sparse regime, we give an explicit single-threshold
    policy and prove the \(0.7222818\)
    guarantee, with an \(O(1/n)\) rate (Theorem~\ref{thm:main}).  Its
    analysis reduces to a scalar inequality (Theorem~\ref{thm:J-negative}).
    We also show that, to the stated precision, this guarantee is
    asymptotically tight for single-threshold policies in this regime
    (Appendix~\ref{app:single-tight}).

    \item We give an online, policy-level transfer from the BPS model
    back to the original i.i.d. items.  The transfer preserves
    implementability and loses only \(O(1/n)\) from collisions, rather than
    merely comparing prophet benchmarks.

    \item We determine the optimal asymptotic ratio \(\Gopt\) of the
    IID-plus-special model without boundedness or sparsity assumptions,
    and show that continuous two-threshold policies attain it
    (Theorem~\ref{thm:tt-main}, proved in Appendix~\ref{app:two-threshold}).
    We characterize \(\Gopt\) by the variational formula
    \eqref{eq:tt-gamma-variational}.  In Section~\ref{app:tt-numerical},
    we certify its value to eight decimal places (\(\Gopt\approx0.72263538\)).
    The matching hard instances give the upper bound \(\Gopt\) for
    prophet secretary (Corollary~\ref{cor:ps-upper}).
\end{itemize}

For the single-threshold guarantee, all reductions and finite-error estimates
are analytic; the only computer-assisted step is the verification of
the boundary inequality in Theorem~\ref{thm:J-negative}.

\paragraph{Organization.}
We present the single-threshold analysis first because it gives an explicit
threshold construction and reduces feasibility to the scalar certificate
\(\Jc(c)<0\). The two-threshold analysis establishes asymptotic optimality but
requires additional LP and approximation arguments, which we develop in the
appendices.

Section~\ref{sec:related-work} reviews related work, and
Section~\ref{sec:model} states the model and both main results.
Section~\ref{sec:coefficients} introduces the auxiliary Bernoulli-plus-special model,
specifies the policy, expresses its reward through acceptance coefficients,
and proves the continuous coefficient bounds.
Section~\ref{sec:finite-transfer} transfers these bounds to finite BPS
instances and proves the gap bound, Section~\ref{sec:original-transfer}
transfers the policy to the original model, and
Section~\ref{sec:boundary-note} gives the boundary verification.

Appendix~\ref{app:two-threshold} proves the two-threshold result.
Sections~\ref{app:tt-poisson}--\ref{app:tt-limit} define the common constant
and present the main argument for asymptotic matching, with technical
lemmas proved in Sections~\ref{app:tt-curve-details}--\ref{app:tt-transfer}.
Section~\ref{app:tt-numerical} describes numerical certification.
Appendix~\ref{app:refinements}, which the proof of
Theorem~\ref{thm:tt-main} does not use, presents the exact finite-count
refinement and an alternative value-free formulation.
Appendix~\ref{app:single-tight} proves the single-threshold tightness result.

\subsection{Related work}
\label{sec:related-work}

\paragraph{Classical and i.i.d. prophet inequalities.}
Krengel and Sucheston established the tight \(1/2\) prophet inequality for
independent nonnegative variables presented in a fixed order, and Samuel-Cahn
showed that a single threshold attains the same guarantee~\cite{krengel1977semiamarts,samuelcahn1984comparison}.  For i.i.d. variables,
Hill and Kertz characterized the optimal finite-\(n\) comparison constants~\cite{hillkertz1982comparisons}.  Kertz completed the comparison and identified
the asymptotic constant through an integral characterization~\cite{kertz1986complete}.  Correa et al. later constructed adaptive threshold
strategies attaining the resulting tight asymptotic competitive ratio of
approximately \(0.745\)~\cite{correa2021thresholds}.

\paragraph{Algorithms for prophet secretary.}
Esfandiari et al. introduced prophet secretary and obtained the
\(1-1/e\) guarantee~\cite{esfandiari2017prophet}.  Azar, Chiplunkar, and Kaplan
first improved this ratio, obtaining
\(1-1/e+1/400\)~\cite{azar2018surpassing}.  Correa, Saona, and Ziliotto then
introduced blind strategies, whose decisions depend on the distribution of the
overall maximum rather than the identity of the arriving item.  They obtained a
\(0.669\) guarantee and showed that no blind strategy can exceed
\(0.675\)~\cite{correa2021blind}.  Harb used sharding and Poissonization to
raise the guarantee to \(0.6724\)~\cite{harb2025sharding}.  Chen, Huang, Li, and
Tang subsequently surpassed the blind-strategy barrier with a
\(0.688\)-competitive activation-based algorithm that treats one significant
item separately from the remaining items~\cite{chen2026largest}.
More recently, Feng, Jin, Wu, and Xiang obtained a \(0.6902\) guarantee
using a time-dependent threshold that requires only the number of items
and the expected maximum, rather than their full distributions~\cite{feng2026meanonly}.
Li~\cite[v2]{li2026runningmax} uses a two-stage mean-only rule. In the first
stage, an item must both exceed the threshold and set a new record.

\paragraph{Upper bounds with one deterministic item.}
The possibility that a worst prophet secretary instance consists of many
i.i.d. items and one deterministic item was raised by Correa et
al.~\cite{correa2021thresholds}.  Correa, Saona, and Ziliotto gave an early hard
instance with many two-point i.i.d. items and one deterministic
item~\cite{correa2021blind}.  Bubna and Chiplunkar enlarged the support of the
i.i.d. distribution and proved a \(0.7254\) upper bound even when the entire
random label order is revealed in advance~\cite{bubna2023order}.
Giambartolomei, Mallmann-Trenn, and Saona analyzed the standard model, in which
the future label order is not revealed, and obtained the \(0.7235\)
upper bound~\cite{giambartolomei2023separating}.  In these constructions the
deterministic item is a reliable fallback, while rare larger i.i.d. values make
stopping at that fallback costly.

\paragraph{Order selection and order-aware random order.}
In the order-selection model, the algorithm chooses the label order before
observing any realization.  Peng and Tang introduced arrival-time design for
this model and obtained a competitive ratio near
\(0.725\)~\cite{pengtang2022order}.  Bubna and Chiplunkar subsequently improved
the guarantee to \(0.7258\)~\cite{bubna2023order}.  This differs from the
order-aware random-order model: there the permutation remains uniformly random,
but its full label sequence is disclosed before the values arrive.  The
\(0.7254\) upper bound of Bubna and Chiplunkar holds even in this stronger
random-order model, thereby separating random order from order
selection~\cite{bubna2023order}.

\paragraph{Small variables and continuous limits.}
Liu et al. developed a variable-decomposition method that separates a bounded
number of exceptional variables from a collection of small variables.  Their
time-based analysis approaches the i.i.d. constant for instances made of small
variables and for frequent instances~\cite{liu2021variable}.  Sharding and
Poissonization likewise replace collections of rare discrete events by a
continuous limiting process
and have proved useful for prophet secretary~\cite{harb2025sharding}.  These
works illustrate how sparse activation events can be organized through
continuous time while retaining quantitative control of the finite instance.

\section{One-special-item prophet secretary models}
\label{sec:model}

We consider \(n\) i.i.d. ordinary items and one special item.
Section~\ref{sec:constant-special-item} defines the model with a fixed special value and states
our single-threshold guarantee under boundedness and sparsity assumptions.
Section~\ref{sec:optimal-ratio} removes these assumptions and states
the optimal asymptotic ratio, which two-threshold policies attain; its proof
is in Appendix~\ref{app:two-threshold}.

\subsection{Constant special item model}
\label{sec:constant-special-item}

For each problem size \(n\), we study a constant-special-item instance with
\(n\) ordinary items whose nonnegative values are i.i.d.:
\[
    X_1,\ldots,X_n\overset{\mathrm{iid}}{\sim}F.
\]
The common distribution \(F\) is known. Write \([n]=\{1,\ldots,n\}\).
We write \(\mathcal L(X\mid Y)\) for the conditional law of \(X\) given \(Y\)
and \(\mathbf 1_E\) for the indicator of an event \(E\).
The remaining, distinguishable special item has a known positive constant
value.  By scaling all item values, we take this value to be \(1\) without
changing the competitive ratio.  All \(n+1\) items are presented in a uniformly
random order, independently of their values.  Upon each arrival, an online
algorithm observes whether the item is ordinary or special and observes its
value.  It may accept the item and stop, or reject it irrevocably.  The
algorithm may use private randomness; its reward is \(0\) if it accepts
nothing.

For an online algorithm \(\mathcal A\), let
\begin{equation}
    \OPT
    :=\E\!\left[\max\{1,X_1,\ldots,X_n\}\right],
    \qquad
    \ALG(\mathcal A)
    :=\E[\text{reward of }\mathcal A].
    \label{eq:original-values}
\end{equation}
Assume that there are fixed
constants \(L<\infty\) and \(H\ge1\) such that every item other than the
special item (that is, every ordinary item) satisfies
\begin{equation}
    0\le X_i\le H\quad\text{a.s.},
    \qquad
    \Prob(X_i>1)\le\frac{L}{n}
    \qquad\text{for every }i\in[n].
    \label{eq:original-assumptions}
\end{equation}
We call this the \emph{bounded sparse regime}.
For \(\Gamma:=0.72228181114\), the first result is:

\begin{theorem}[Bounded sparse regime]
\label{thm:main}
There are constants \(C\) and \(n_0\), depending only on \(L\) and
\(H\), such that for every \(n\ge n_0\), every instance satisfying
\eqref{eq:original-assumptions} admits an online algorithm \(\mathcal A\)
with
\begin{equation}
    \ALG(\mathcal A)\ge\bigl(\Gamma-C/n\bigr)\OPT.
    \label{eq:main-guarantee}
\end{equation}
In particular, the competitive ratio is at least \(0.7222818\) for all
sufficiently large \(n\).
\end{theorem}

\subsection{\texorpdfstring{Optimal ratio without boundedness or sparsity}{Optimal ratio without boundedness or sparsity}}
\label{sec:optimal-ratio}

We now drop \eqref{eq:original-assumptions} and keep the definitions of
\(\OPT\) and \(\ALG\) in \eqref{eq:original-values}.  For intermediate
arguments we allow the fixed special value to be \(a\ge0\), and write
\[
 \OPT_n(F,a)=\E\max\{a,X_1,\ldots,X_n\},\qquad
 \operatorname{ONL}_n(F,a)=\sup_{\mathcal A}\ALG_n(\mathcal A;F,a).
\]
Here \(\ALG_n(\mathcal A;F,a)\) is the expected reward of \(\mathcal A\) on this input.
The supremum is over online algorithms in the model of
Section~\ref{sec:constant-special-item}, which does not reveal the future
label order.  We call an input \((F,a)\) \emph{legal} if
\(0<\OPT_n(F,a)<\infty\); no other assumption is made.  For \(a>0\), scaling
reduces to \(a=1\); the case \(a=0\) is handled by approximation in
Section~\ref{app:tt-poisson}.

\begin{definition}[Optimal worst-input ratios]
\label{def:tt-values}
For \(n\ge1\) and \(0\le c\le1\), let
\begin{equation}
 \Gamma_n(c)=\inf_{F,a:\,F(a)^n=c}
       \frac{\operatorname{ONL}_n(F,a)}{\OPT_n(F,a)},\qquad
 \Gamma_n=\inf_{0\le c\le1}\Gamma_n(c),
 \label{eq:tt-values}
\end{equation}
where the infima range over legal inputs.
\end{definition}

Thus \(c=F(a)^n\) is the probability that no ordinary item exceeds the
special value, as in Section~\ref{sec:coefficients}, and \(\Gamma_n(c)\) and
\(\Gamma_n\) are the optimal worst-input ratios at fixed \(c\) and over all
inputs, respectively.

\begin{definition}[Two-threshold policies]
\label{def:two-threshold}
For an ordinary value \(x\), use an independent uniform random variable
\(\xi\in[0,1]\) and the left limit \(F(x^-)=\Prob(X_1<x)\) to define
\begin{equation}
 U=F(x^-)+\xi(F(x)-F(x^-)),\qquad q=U^n.
 \label{eq:tt-quantile}
\end{equation}
State \(i=1\) means the special item is still unseen; \(i=0\) means it has
been rejected.  A \emph{continuous-time two-threshold policy} is given by
continuous nonincreasing curves \(T_0\le T_1\) on \([c,1]\) and a special
opening time \(\widetilde T_*\in[0,1]\).  Until its first acceptance, it
rejects ordinary items with \(q\le c\), accepts an ordinary item with
\(q>c\) arriving at time \(t\) in state \(i\) when \(t\ge T_i(q)\), and
accepts the special item when \(t\ge \widetilde T_*\).
\end{definition}

Independent randomization is used for different items.  Then \(U\) is
uniform on \([0,1]\), \(x=F^{-1}(U)\) almost surely, and the largest of the
\(n\) coordinates \(q\) is uniform.  Here \(F^{-1}(u)=\inf\{x:F(x)\ge u\}\).
Thus \(q\) is a probability coordinate, as in Section~\ref{sec:coefficients}.
Arrival times are private clocks, generated as in
Section~\ref{sec:coefficients} by assigning presampled uniform order
statistics to successive arrivals.  The special opening time
\(\widetilde T_*\) is a free parameter; it is not given by
\eqref{eq:special-threshold}.

\begin{theorem}[Asymptotic optimality]
\label{thm:tt-main}
The limit
\(\Gopt =\lim_{n\to\infty}\Gamma_n\) exists.  For every \(n\ge2\), continuous
two-threshold policies, with opening curves depending only on \(n,c\),
can be chosen so that every legal input satisfies
\begin{equation}
 \frac{\ALG_n}{\OPT_n}\ge\Gopt-\frac{\log n+2}{n}.
 \label{eq:tt-main-lower}
\end{equation}
There are legal inputs \((F_n,1)\) for which
\begin{equation}
 \frac{\operatorname{ONL}_n(F_n,1)}{\OPT_n(F_n,1)}
 \le\Gopt+\frac{3+10(1+\log n)^2}{n},\qquad
 \frac{\operatorname{ONL}_n(F_n,1)}{\OPT_n(F_n,1)}\longrightarrow\Gopt.
 \label{eq:tt-main-upper}
\end{equation}
\end{theorem}

The theorem includes atoms, unbounded integrable inputs, and distributions
varying with \(n\).  The constant \(\Gopt\) is characterized by the
variational formula \eqref{eq:tt-gamma-variational} in
Section~\ref{app:tt-poisson}, and the certified bounds
in Section~\ref{app:tt-numerical} give \(\Gopt\approx0.72263538\).  The proof
is in Appendix~\ref{app:two-threshold}.

\paragraph{Proof idea.}
In an auxiliary Poisson model with fixed quantile classes, every input is a
nonnegative combination of nested value layers, so a policy works on all
inputs exactly when it protects every layer.  LP duality over mixtures of
policies, together with a small observation bonus that makes optimal
responses agree, shows that a single ordered two-threshold policy protects
every layer up to arbitrarily small loss from the worst-profile value (Lemma~\ref{lem:tt-direct-common}).
A comparison between the auxiliary and original models with error
\(O((1+\lambda)^2/n)\) for \(\lambda=-\log c>0\) (Lemma~\ref{lem:tt-uniform-rate}) and a truncation of
small quantiles (Lemma~\ref{lem:tt-truncation}) then give the matching
bounds.

\begin{corollary}[Upper bound for prophet secretary]
\label{cor:ps-upper}
Consider prophet secretary in the standard model: independent items with
known distributions arrive in uniformly random order, and the algorithm
observes the identity and value of each arriving item but not the future
order.  For every \(n\ge2\) there is an instance with \(n+1\) items on which
every online algorithm earns at most
\[
 \Bigl(\Gopt+\frac{3+10(1+\log n)^2}{n}\Bigr)
 \E[\text{maximum value}].
\]
Hence no online algorithm for prophet secretary has competitive ratio
larger than \(\Gopt\).
\end{corollary}

\begin{proof}
The inputs \((F_n,1)\) of Theorem~\ref{thm:tt-main} consist of \(n\) i.i.d.
items with law \(F_n\) and one item of deterministic value \(1\).  They are
prophet secretary instances with \(n+1\) independent items, and the online
algorithms of Section~\ref{sec:constant-special-item} are exactly the online
algorithms for these instances, since ordinary labels can be simulated by
an independent uniform permutation.  Hence \eqref{eq:tt-main-upper} bounds every
algorithm on them.  The competitive ratio of an algorithm is at most its
ratio on each of these instances; letting \(n\to\infty\) gives the last
claim.
\end{proof}

\begin{remark}[Certifying the comparison with \(0.7235\)]
\label{rem:ps-upper-certify}
Using a single 513-class input, Section~\ref{app:tt-numerical} certifies
\(\Gopt\le0.722635384393573\).  This improves on the \(0.7235\) bound
of~\cite{giambartolomei2023separating}.
\end{remark}

\begin{remark}[Single versus two thresholds]
\label{rem:single-vs-two}
Theorem~\ref{thm:tt-main} is stronger than Theorem~\ref{thm:main} in both
the constant and the assumptions; numerically \(\Gopt-\Gamma\approx
3.5\times10^{-4}\).  
Appendix~\ref{app:single-tight} shows that the single-threshold guarantee
is asymptotically tight to the stated precision in the bounded sparse regime.
Theorem~\ref{thm:main} remains of independent interest
because its policy is explicit.  The opening times \(T(q_j)\) and \(T_*(c)\)
of Section~\ref{sec:fib-algorithm} are given by a one-dimensional integral and an explicit formula,
the ordinary opening curve does not depend on whether the special item has
been seen, and the proof is analytic apart from the scalar inequality of
Theorem~\ref{thm:J-negative}.  The curves in Theorem~\ref{thm:tt-main} come
from LP duality and limiting arguments, and no closed form is known for
them.
\end{remark}

\section{Auxiliary Bernoulli-plus-special model and algorithm}
\label{sec:coefficients}

In this section, we introduce the auxiliary Bernoulli-plus-special (BPS) model, and later we reduce our IID-plus-special model to this model.

\subsection{Definition of the model}
\label{sec:fib-model}

\begin{definition}[BPS model]
	\label{def:fib}
	The \emph{Bernoulli-plus-special (BPS) model} consists of one special
	item with deterministic value \(1\), and \(N \geq 1\) independent ordinary atoms indexed by $[N]$, where atom \(j\) has
	value \(v_j>1\) with probability \(p_j \in (0, 1)\) and value \(0\) otherwise.  All
	\(N+1\) items arrive in uniformly random order, independently of the
	activations.

	By relabeling the items, we assume $v_1\ge v_2 \geq \cdots\ge v_N$.  Break ties in a fixed order, with smaller indices taking priority.
\end{definition}

We use $N$ instead of $n$, as later when we reduce the IID-plus-special model to the BPS model, we shall use $n$ to denote the number of ordinary items in the original instance.

We say an item $j$ is active if its realized value is $v_j$.  We use $Z_j \in \{0, 1\}$ to indicate if it is active. So $Z_j\sim\Ber(p_j)$, and all $Z_j$ variables are independent.  Then $B_j:=v_jZ_j$ is the realized value of item $j$.

Let
\begin{equation}
    \OPT^{\BPS}
    :=\E\!\left[\max\left\{1,\max_{1\le j\le N}B_j\right\}\right],
    \qquad
    \ALG^{\BPS}(\mathcal A)
    :=\E[\text{reward of }\mathcal A].
    \label{eq:fib-values}
\end{equation}

The expected number of active atoms, the largest activation probability,
and the expected total value of the active atoms are, respectively,
\begin{equation}
    \Lambda:=\sum_{j=1}^{N}p_j,
    \qquad
    p^{\max}:=\max_{1\le j\le N}p_j,
    \qquad
    \Vbd:=\sum_{j=1}^{N}p_jv_j.
    \label{eq:fib-assumptions}
\end{equation}

In our analysis, we first study a continuous version motivated by
\(p^{\max}\to0\) with bounded total activation mass \(\Lambda\).
Later in Section~\ref{sec:finite-transfer} we bound the difference between the two models using the three parameters.  In particular,  the reduction in Section~\ref{sec:original-transfer} produces instances with \(p^{\max}=O(1/n)\) and \(\Lambda=O(1)\).

\subsection{The BPS algorithm}
\label{sec:fib-algorithm}

We now specify the online algorithm for the auxiliary BPS model.  All opening
times below are computed before the arrivals from the known activation
probabilities.  During the online run, the algorithm only compares the clock of
the current arrival with its precomputed opening time.

We use $q_j := \prod_{i < j} (1 - p_i)$ to denote the probability that all items with lower indices are inactive.  Let \(c:=\prod_{j=1}^{N}(1-p_j)\), the probability that all ordinary atoms are inactive; we have \(0<c<1\).  Set \(q_{N+1}:=c\).

We choose the ordinary opening curve to calibrate the limiting acceptance
coefficients, and the special opening time to make the limiting special
coefficient constraint tight. Set
\begin{equation}
    d:=\frac1\Gamma-1,
    \qquad
    D(q):=q(1-\log q)+d.
    \label{eq:basic-functions}
\end{equation}
Define the ordinary threshold
\begin{equation}
    T(q):=\int_q^1\frac{dx}{D(x)},
    \label{eq:ordinary-threshold}
\end{equation}
and, for \(0<c<1\), the special threshold
\begin{equation}
    T_*(c)
    :=
    T(c)
    +\frac1{\log c}
      \log\!\left(
        c^{1-T(c)}-\frac{c\log c}{D(c)}
      \right),
    \label{eq:special-threshold}
\end{equation}
with \(T_*(1):=1-\Gamma\).

The BPS algorithm \(\mathcal A^{\BPS}\) acts as follows. Randomly and independently assign each of the $N+1$ items an arrival time, uniformly distributed in $[0, 1]$. Now consider items in increasing order of arrival times. Reject inactive atoms. For an active atom or the special item arriving at time $t$, proceed as follows:
\begin{itemize}
	\item if the item is an atom $j$, we accept it if \(t\ge T(q_j)\), and reject it otherwise.
	\item if the item is the special item, we accept it if \(t\ge T_*(c)\), and reject it otherwise.
\end{itemize}
When an item is accepted, the algorithm terminates. The ordinary opening curve is the same whether the special item is unseen or has been rejected; this is the single-threshold policy considered in the main text. For convenience, we say an atom $j \in [N]$ is eligible if it is active, and arrives at or after time $T(q_j)$. We say $T(q_j)$ is the open time for $j$, and $T_*(c)$ is the open time for the special item. 

To implement this rule online, sample and sort \(N+1\) independent
uniform times in advance, and assign them successively to the observed
arrivals. Since the arrival order is uniformly random and independent
of these times, the resulting labeled times have the same joint
distribution as independent uniform times.

\begin{theorem}[BPS guarantee]
\label{thm:fib-main}
For every BPS instance,
\[
    \ALG^{\BPS}(\mathcal A^{\BPS})
    \ge\biggl(\Gamma-\frac5c\sum_{j=1}^Np_j^2\biggr)\OPT^{\BPS}.
\]
\end{theorem}

\subsection{Exact coefficient identities}
\label{sec:exact-coefficients}

Fix one BPS instance.  For each \(j\), let \(E_j\) be the event that atom
\(j\) is active and every higher-priority atom is inactive.  The events
\(E_j\) are disjoint and \(\Prob(E_j)=p_jq_j\); on \(E_j\), atom \(j\) carries
the prophet reward.  Equal values cause no ambiguity because their priority
order is fixed.  If every ordinary atom is inactive, an event of probability
\(c\), the prophet takes the special item of value \(1\).  Thus the definitions
of \(q_j\) and \(c\) give the exact decomposition
\begin{equation}
    \OPT^{\BPS}=\sum_{j=1}^N v_jp_jq_j+c.
    \label{eq:opt-coefficients}
\end{equation}

For an online algorithm \(\mathcal A\), let
\[
    r_j(\mathcal A):=\Prob(\mathcal A\text{ accepts }j\mid Z_j=1),
    \qquad
    r_*(\mathcal A):=\Prob(\mathcal A\text{ accepts the special item}).
\]
The unconditional probability that atom \(j\) is both active and accepted is
\(p_jr_j(\mathcal A)\), and the special item has value \(1\).  Hence the above
definitions give the second exact decomposition
\begin{equation}
    \ALG^{\BPS}(\mathcal A)
    =\sum_{j=1}^Nv_jp_jr_j(\mathcal A)+r_*(\mathcal A).
    \label{eq:alg-coefficients}
\end{equation}
Subtracting \(\Gamma\) times \eqref{eq:opt-coefficients} from
\eqref{eq:alg-coefficients} and grouping the ordinary and special terms gives
\begin{equation}
    \ALG^{\BPS}(\mathcal A)-\Gamma\OPT^{\BPS}
    =
    \sum_{j=1}^Np_jv_j\bigl(r_j(\mathcal A)-\Gamma q_j\bigr)
    +r_*(\mathcal A)-\Gamma c.
    \label{eq:coefficient-identity}
\end{equation}

Identity~\eqref{eq:coefficient-identity} is exact and identifies precisely
what remains to prove.  If, for some \(\varepsilon\ge0\),
\[
    r_j(\mathcal A)\ge\Gamma q_j-\varepsilon\quad(1\le j\le N),
    \qquad
    r_*(\mathcal A)\ge\Gamma c-\varepsilon,
\]
then \eqref{eq:coefficient-identity} and the definition of \(\Vbd\) imply
\[
    \ALG^{\BPS}(\mathcal A)-\Gamma\OPT^{\BPS}
    \ge-(1+\Vbd)\varepsilon.
\]
Thus the numerical values \(v_j\) no longer enter the central policy analysis.
The rest of this section proves the coefficient targets in the continuous
small-atom limit, and Section~\ref{sec:finite-transfer} transfers them to the
actual finite coefficients.

\subsection{Continuous coefficients}
\label{sec:continuous-olb}

After defining the limiting coefficients below, we state in
Section~\ref{sec:certificate-lemma} the scalar inequality on which the
analysis rests, Theorem~\ref{thm:J-negative}, which is verified with computer
assistance in Section~\ref{sec:boundary-note}.  We then state the main lemma
of this section, Lemma~\ref{lem:continuous-coefficients}, and explain why it
yields the targets of Section~\ref{sec:exact-coefficients}.
Sections~\ref{sec:ordinary-calibration}--\ref{sec:scalar-boundary} prove the
lemma.

\paragraph{The measure \(dq/q\).}
Consider the regime in which \(p^{\max}\) is small.  For each atom \(j\), the
relation \(q_{j+1}=q_j(1-p_j)\) gives
\[
    p_j
    =1-\frac{q_{j+1}}{q_j}
    =\frac{q_j-q_{j+1}}{q_j}
    \approx\int_{q_{j+1}}^{q_j}\frac{dq}{q},
\]
where the error is \(O(p_j^2)\), because the integral equals
\(-\log(1-p_j)=p_j+O(p_j^2)\).  Summing over the atoms with
\(q_j\in[q',q'']\), we see that for \(c\le q'<q''\le1\), the integral
\(\int_{q'}^{q''}dq/q\) is approximately the expected number of active atoms
whose coordinate \(q_j\) lies in \([q',q'']\).  Thus \(dq/q\) acts as the
density of active atoms in the coordinate \(q\), and a sum
\(\sum_jp_jf(q_j)\) over atoms is approximated by \(\int_c^1f(q)\,dq/q\);
Section~\ref{sec:gap-bound} bounds the error
(see~\eqref{eq:hazard-riemann-sum}).

Write \(x_+:=\max\{x,0\}\).  For \(0<c\le1\), define the cumulative ordinary
hazard\footnote{The name comes from survival analysis, where the
cumulative hazard of a random time \(\tau\) is \(-\log\Prob(\tau>t)\).  Here
\(\tau\) is the arrival time of the first eligible active ordinary atom; in
the small-atom limit these arrivals form a Poisson process with
\(\Haz_c(t)\) expected points in \([0,t]\), so
\(\Prob(\tau>t)=e^{-\Haz_c(t)}\).  This is the survival factor in
\eqref{eq:continuous-ordinary-coefficient}
and~\eqref{eq:continuous-special-coefficient}.}, the expected number of eligible active atoms that have arrived by
time \(t\):
\begin{equation}
    \Haz_c(t):=\int_c^1(t-T(q))_+\,\frac{dq}{q}.
    \label{eq:continuous-hazard}
\end{equation}

For an active atom at rank \(q\), the factor \((t-T(q))_+\) is the
probability that its uniform arrival time lies in \([T(q),t]\).

For a tentative special threshold \(u\), define
\begin{align}
    r_c(q;u)
    &:=
      \int_{T(q)}^1
      e^{-\Haz_c(t)}\bigl(1-(t-u)_+\bigr)\,dt,
      &&c\le q\le1,
      \label{eq:continuous-ordinary-coefficient}\\
    r_c^*(u)
    &:=
      \int_u^1e^{-\Haz_c(t)}\,dt.
      \label{eq:continuous-special-coefficient}
\end{align}
Here \(u\) is a
free parameter: \(r_c(q;u)\) and \(r_c^*(u)\) are the limiting acceptance
probabilities of an ordinary atom at coordinate \(q\), conditional on its being
active, and of the special item, for the policy that keeps the ordinary opening
times \(T(q)\) but opens the special item at time \(u\).  The algorithm
\(\mathcal A^{\BPS}\) corresponds to \(u=T_*(c)\), chosen in Step~2
(Section~\ref{sec:special-boundary}).  In these
integrals, \(e^{-\Haz_c(t)}\) is the probability of surviving the eligible ordinary atoms up
to time \(t\), while \(1-(t-u)_+\) is the probability that the special item has
not arrived during \([u,t]\).

\subsection{The certificate and the main lemma}
\label{sec:certificate-lemma}

For fixed \(0<c<1\), let \(x(c)\in(0,1)\) be the unique solution of
\begin{equation}
    d\bigl(c^{x-1}-1\bigr)+xc\log c=0.
    \label{eq:x-root}
\end{equation}
The left side is positive at \(x=0\), negative at \(x=1\), and has derivative
\[
    \log c\bigl(dc^{x-1}+c\bigr)<0.
\]
The following certificate compares \(T(c)\) with the zero of the ordinary
boundary function \(b_c\) in Step~3 (Section~\ref{sec:scalar-boundary}):
\begin{equation}
    \Jc(c)
    :=
    T(c)-1
    +\frac1{\log c}
      \log\!\left(\frac{d}{x(c)D(c)}\right).
    \label{eq:J}
\end{equation}

The following scalar inequality is the only computer-assisted input to this
core proof.
\begin{theorem}[One-dimensional certificate]
\label{thm:J-negative}
For the constant \(\Gamma\) fixed in Section~\ref{sec:model},
\begin{equation}
    \Jc(c)<0
    \qquad(0<c<1).
    \label{eq:J-negative}
\end{equation}
\end{theorem}

We use Theorem~\ref{thm:J-negative} as an input in this section and prove it
in Section~\ref{sec:boundary-note} by a computer-assisted verification.

\begin{remark}[Choice of \(\Gamma\)]
\label{rem:gamma-choice}
To the stated precision, \(\Gamma\) is the largest value for which
\eqref{eq:J-negative} holds.  Numerically, the maximum of \(\Jc\) over
\((0,1)\) is attained near \(c\approx0.650\) and is about
\(-8\times10^{-12}\) for the stated \(\Gamma\); increasing \(\Gamma\) by
\(5\times10^{-10}\) makes it positive.  The certificate for
Theorem~\ref{thm:J-negative} must therefore resolve \(\Jc\) to roughly this
accuracy near its maximum.
\end{remark}

The main lemma of this section states that, with the special opening time
\(T_*(c)\) of~\eqref{eq:special-threshold}, every continuous coefficient meets
its target.
\begin{lemma}[Continuous coefficients]
\label{lem:continuous-coefficients}
For every \(0<c\le q\le1\),
\[
    r_c(q;T_*(c))\ge\Gamma q,
    \qquad
    r_c^*(T_*(c))\ge\Gamma c.
\]
\end{lemma}

Recall that \(u=T_*(c)\) corresponds to the actual algorithm \(\mathcal A^{\BPS}\).  Thus, in
the continuous model, \(r_c(q;T_*(c))\) is the probability that the atom at
coordinate \(q\) is accepted, conditional on its being active, and
\(r_c^*(T_*(c))\) is the probability that the special item is accepted.
Lemma~\ref{lem:continuous-coefficients} is therefore the continuous form of the
targets \(r_j\ge\Gamma q_j\) and \(r_*\ge\Gamma c\) of
Section~\ref{sec:exact-coefficients}; Section~\ref{sec:finite-transfer}
transfers it to the finite coefficients.

\paragraph{Plan of the proof.}
The rest of this section proves Lemma~\ref{lem:continuous-coefficients} in
three steps.  Step~1 (Section~\ref{sec:ordinary-calibration}) shows that the
ordinary opening curve gives all ordinary levels the same slack, so the
ordinary targets reduce to the lowest level \(q=c\).  Step~2
(Section~\ref{sec:special-boundary}) shows that the special opening time
\(T_*(c)\) is feasible and meets the special target with equality.  Step~3
(Section~\ref{sec:scalar-boundary}) shows that the remaining ordinary target at
\(q=c\) is equivalent to \(\Jc(c)\le0\), which Theorem~\ref{thm:J-negative}
provides.

\subsection{\texorpdfstring{Step 1 in the proof of Lemma~\ref{lem:continuous-coefficients}: Ordinary atoms}{Step 1 in the proof of Lemma \getrefnumber{lem:continuous-coefficients}: Ordinary atoms}}
\label{sec:ordinary-calibration}

We first reduce the ordinary targets to the lowest level \(q=c\).

\begin{lemma}[Ordinary calibration]
\label{lem:ordinary-calibration}
If \(u\ge T(c)\), then
\begin{equation}
    r_c(q;u)=r_c(c;u)+\Gamma(q-c),
    \qquad c\le q\le1.
    \label{eq:ordinary-calibration}
\end{equation}
Hence \(r_c(c;u)\ge\Gamma c\) implies
\(r_c(q;u)\ge\Gamma q\) for all \(q\in[c,1]\).
\end{lemma}

\begin{proof}
By definition,
\[
    T'(q)=-\frac1{D(q)}.
\]
Since \(T(q)\le T(c)\le u\), the special item does not affect survival at the
opening time \(T(q)\).  Moreover,
\[
    \Haz_c(T(q))
    =\int_q^1(T(q)-T(x))\,\frac{dx}{x}.
\]
Both sides of
\[
    \Haz_c(T(q))=-\log(\Gamma D(q))
\]
vanish at \(q=1\), and both have derivative \(\log q/D(q)\).
Hence
\begin{equation}
    e^{-\Haz_c(T(q))}=\Gamma D(q).
    \label{eq:survival-at-threshold}
\end{equation}
Differentiating \eqref{eq:continuous-ordinary-coefficient} now gives
\[
    \frac{d}{dq}r_c(q;u)
    =-T'(q)e^{-\Haz_c(T(q))}
    =\Gamma,
\]
which proves \eqref{eq:ordinary-calibration}.
\end{proof}

It therefore suffices to find a special opening time \(u\ge T(c)\) that meets
the special target and the ordinary target at \(q=c\).

\subsection{\texorpdfstring{Step 2 in the proof of Lemma~\ref{lem:continuous-coefficients}: The special boundary}{Step 2 in the proof of Lemma \getrefnumber{lem:continuous-coefficients}: The special boundary}}
\label{sec:special-boundary}

We next choose the special opening time.  Fix \(0<c<1\) and abbreviate
\[
    t_0:=T(c).
\]
For \(t\ge t_0\), all ordinary levels are eligible.  By
\eqref{eq:survival-at-threshold},
\begin{equation}
    e^{-\Haz_c(t)}=\Gamma D(c)\,c^{\,t-t_0}.
    \label{eq:post-boundary-survival}
\end{equation}
Hence, for a special opening time \(u\in[t_0,1]\), the ordinary target
\(r_c(c;u)\ge\Gamma c\) and the special target \(r_c^*(u)\ge\Gamma c\),
divided by \(\Gamma\), read
\begin{align}
    D(c)\left[
      \int_{t_0}^{u}c^{\,t-t_0}\,dt
      +\int_u^1c^{\,t-t_0}(1-t+u)\,dt
    \right]
    &\ge c,
    \tag{OB}\label{eq:ordinary-boundary}\\
    D(c)\int_u^1c^{\,t-t_0}\,dt
    &\ge c.
    \tag{SB}\label{eq:special-boundary}
\end{align}
The first left side increases with \(u\), whereas the second decreases.
We therefore take the latest threshold allowed by equality in
\eqref{eq:special-boundary}:
\begin{equation}
    c^{u-t_0}
    =
    c^{1-t_0}-\frac{c\log c}{D(c)}.
    \label{eq:special-tight}
\end{equation}
Solving \eqref{eq:special-tight} gives \(u=T_*(c)\) from
\eqref{eq:special-threshold}.

It remains to check that this \(u\) lies in \([t_0,1]\).  Let
\begin{equation}
    I:=\int_0^1\frac{dx}{D(x)}.
    \label{eq:I}
\end{equation}
Equation \eqref{eq:x-root} implies \(x(c)\to1\) as \(c\downarrow0\),
and hence
\[
    \lim_{c\downarrow0}\Jc(c)=I-1.
\]
Theorem~\ref{thm:J-negative} therefore implies \(I\le1\).

\begin{lemma}[Feasibility of \(T_*(c)\)]
\label{lem:special-feasibility}
If \(I\le1\), then \(T_*(c)\in[t_0,1]\), and
\eqref{eq:special-boundary} holds with equality.
\end{lemma}

\begin{proof}
Set \(a=-\log c>0\).  Since \(D'(x)=-\log x\), for \(0<x\le c\),
\[
    D(x)\le D(c)-a(c-x).
\]
Moreover, \(D(c)-ac=d+c>0\).  Using \(I\le1\),
\[
    1-t_0
    \ge\int_0^c\frac{dx}{D(x)}
    \ge\frac1a\log\!\left(\frac{D(c)}{D(c)-ac}\right).
\]
It follows that
\[
    c^{1-t_0}
    \le1+\frac{c\log c}{D(c)},
\]
or
\[
    c^{1-t_0}-\frac{c\log c}{D(c)}\le1.
\]
The expression on the left is larger than \(c^{1-t_0}\), so
\eqref{eq:special-tight} has a unique solution in \([t_0,1]\).
\end{proof}

Thus, with \(u=T_*(c)\), the special target holds with equality, and
\(u\ge T(c)\), so Lemma~\ref{lem:ordinary-calibration} applies.

\subsection{\texorpdfstring{Step 3 in the proof of Lemma~\ref{lem:continuous-coefficients}: One scalar boundary}{Step 3 in the proof of Lemma \getrefnumber{lem:continuous-coefficients}: One scalar boundary}}
\label{sec:scalar-boundary}

With the special opening time fixed by \eqref{eq:special-tight}, only the
ordinary boundary inequality \eqref{eq:ordinary-boundary} remains to verify.
We reduce it to the certificate.
The integral in \eqref{eq:ordinary-boundary} is
\[
    \frac{-1+uc^{1-t_0}}{\log c}
    +\frac{c^{1-t_0}-c^{u-t_0}}{(\log c)^2}.
\]
After substituting \eqref{eq:special-tight}, the ordinary boundary is
\begin{equation}
    b_c(t_0)\ge0,
    \label{eq:boundary-slack}
\end{equation}
where the boundary slack is
\begin{equation}
    b_c(v)
    :=
    \frac{d}{D(c)}c^{v-1}
    -v
    -\frac1{\log c}
      \log\!\left(
        c^{1-v}-\frac{c\log c}{D(c)}
      \right).
    \label{eq:boundary-slack-function}
\end{equation}
Indeed, the left side of \eqref{eq:ordinary-boundary} minus \(c\) equals
\[
    -\frac{D(c)c^{1-t_0}}{\log c}\,b_c(t_0),
\]
and the prefactor is positive.

\begin{lemma}[Boundary equivalence]
\label{lem:boundary-equivalence}
Fix \(0<c<1\), assume \(I\le1\), and set \(u=T_*(c)\).  Then
\eqref{eq:ordinary-boundary} holds if and only if \(\Jc(c)\le0\).
\end{lemma}

\begin{proof}
\[
    b_c'(v)
    =
    \frac{d}{D(c)}c^{v-1}\log c
    -1+
    \frac{c^{1-v}}
         {c^{1-v}-c\log c/D(c)}
    <0.
\]
Thus \(b_c(v)\) is strictly decreasing.  With the substitution
\[
    x=\frac{d}{D(c)c^{1-v}},
\]
the equation \(b_c(v)=0\) becomes \eqref{eq:x-root}.  Hence the unique zero
of \(b_c\) is
\[
    1-\frac1{\log c}
      \log\!\left(\frac{d}{x(c)D(c)}\right).
\]
Therefore
\[
    b_c(T(c))\ge0
    \quad\Longleftrightarrow\quad
    \Jc(c)\le0.
\]
\end{proof}

We can now assemble the proof.

\begin{proof}[Proof of Lemma~\ref{lem:continuous-coefficients}]
For \(c=1\), there is no ordinary hazard and \(1-T_*(1)=\Gamma\).  Hence
\(r_1^*(T_*(1))=\Gamma\), and the only ordinary level \(q=1\) has
\(r_1(1;T_*(1))=1-\Gamma^2/2\ge\Gamma\), since \(\Gamma\le\sqrt3-1\).

Now let \(0<c<1\).  Theorem~\ref{thm:J-negative} gives \(I\le1\), so by
Lemma~\ref{lem:special-feasibility} the opening time \(T_*(c)\) lies in
\([t_0,1]\) and \eqref{eq:special-boundary} holds with equality; that is,
\(r_c^*(T_*(c))=\Gamma c\).  By Lemma~\ref{lem:boundary-equivalence} and
Theorem~\ref{thm:J-negative}, \eqref{eq:ordinary-boundary} holds; that is,
\(r_c(c;T_*(c))\ge\Gamma c\).  Since \(T_*(c)\ge T(c)\),
Lemma~\ref{lem:ordinary-calibration} gives
\(r_c(q;T_*(c))=r_c(c;T_*(c))+\Gamma(q-c)\ge\Gamma q\) for every
\(q\in[c,1]\).
\end{proof}

Since Lemmas~\ref{lem:ordinary-calibration}
and~\ref{lem:boundary-equivalence} are equivalences, for this policy the
continuous targets hold for all \(c\) exactly when \(\Jc\le0\) on \((0,1)\).
This is why \(\Gamma\) is essentially the largest constant for which the
analysis works (Remark~\ref{rem:gamma-choice}).

\section{\texorpdfstring{From continuous to finite BPS coefficients}{From continuous to finite BPS coefficients}}
\label{sec:finite-transfer}

Lemma~\ref{lem:continuous-coefficients} establishes the target inequalities for the
ideal continuous coefficients.  An actual BPS instance has finitely many atoms,
so its survival probabilities are finite products rather than the exponential
survival function \(e^{-\Haz_c(t)}\).  We now write the exact finite coefficients,
collect their possible shortfall from the targets in one quantity \(\gapc\), and
reduce Theorem~\ref{thm:fib-main} to an explicit
bound on \(\gapc\).  All bounds in this section hold for a single fixed
instance, with no limit and no assumption on its parameters.

Fix one BPS instance and write
\[
    T_j:=T(q_j),
    \qquad
    r_j:=r_j(\mathcal A^{\BPS}),
    \qquad
    r_*:=r_*(\mathcal A^{\BPS}).
\]
For the algorithm \(\mathcal A^{\BPS}\), conditioning on the arrival time of an active
ordinary atom gives
\begin{equation}
    r_j
    =
    \int_{T_j}^1
      \prod_{k\ne j}
      \bigl(1-p_k(t-T_k)_+\bigr)
      \bigl(1-(t-T_*(c))_+\bigr)\,dt.
    \label{eq:finite-ordinary-coefficient}
\end{equation}
Indeed, \(p_k(t-T_k)_+\) is the probability that atom \(k\) is active and
arrives in \([T_k,t]\).  The last factor is the probability that the special
item has not arrived in its eligible interval \([T_*(c),t]\).  Conditioning
instead on the arrival time of the special item gives
\begin{equation}
    r_*
    =
    \int_{T_*(c)}^1
      \prod_{k=1}^N\bigl(1-p_k(t-T_k)_+\bigr)\,dt.
    \label{eq:finite-special-coefficient}
\end{equation}

Define the largest coefficient deficit
\begin{equation}
    \gapc
    :=
    \max\left\{
      0,
      \max_{1\le j\le N}(\Gamma q_j-r_j),
      \Gamma c-r_*
    \right\}.
    \label{eq:gap}
\end{equation}

By definition of \(\gapc\),
\[
    r_j\ge\Gamma q_j-\gapc\quad(1\le j\le N),
    \qquad
    r_*\ge\Gamma c-\gapc.
\]
Substitution into \eqref{eq:coefficient-identity}, with \(\sum_jp_jv_j=\Vbd\), gives the exact implication
\[
    \ALG^{\BPS}(\mathcal A^{\BPS})-\Gamma\OPT^{\BPS}
    \ge-(1+\Vbd)\gapc.
\]

\begin{lemma}[Gap bound]
\label{lem:gap-bound}
For every BPS
instance,
\begin{equation}
    \gapc\le5\sum_{j=1}^Np_j^2\le5p^{\max}\Lambda.
    \label{eq:gap-bound}
\end{equation}
\end{lemma}

\begin{proof}[Proof of Theorem~\ref{thm:fib-main}]
Since \(q_j\ge c\) for every \(j\), \eqref{eq:opt-coefficients} gives
\(\OPT^{\BPS}\ge c\sum_jv_jp_j+c=c(1+\Vbd)\).  Hence
the preceding implication and Lemma~\ref{lem:gap-bound}, whose proof is given in Section~\ref{sec:gap-bound}, give
\begin{align*}
    \ALG^{\BPS}(\mathcal A^{\BPS})
    &\ge
    \Gamma\OPT^{\BPS}-(1+\Vbd)\gapc\\
    &\ge\Gamma\OPT^{\BPS}-\frac{\gapc}{c}\OPT^{\BPS}\\
    &\ge\biggl(\Gamma-\frac5c\sum_{j=1}^Np_j^2\biggr)\OPT^{\BPS}.
\end{align*}
\end{proof}

\begin{remark}[Small atoms]
\label{rem:small-atoms}
The bound in Theorem~\ref{thm:fib-main} is meaningful when the atoms are
small.  If \(p^{\max}\le1/2\), then \(-\log(1-p_j)\le2p_j\) gives
\(c\ge e^{-2\Lambda}\), so the loss term is at most
\(5e^{2\Lambda}\Lambda p^{\max}\).  In particular, the ratio is at least
\(\Gamma-o(1)\) along any sequence of instances with \(\Lambda\) bounded and
\(p^{\max}\to0\).  No bound on \(\Vbd\) is needed, and none of these limits
is used in the proofs.
\end{remark}

\subsection{Proof of the gap bound}
\label{sec:gap-bound}

We prove Lemma~\ref{lem:gap-bound}, which supplies the error estimate
used above.  The argument has two steps:
approximate the finite cumulative hazard by \(\Haz_c(t)\), and then
compare the resulting survival probabilities.  Substitution into the
exact coefficient formulas yields the required bound on \(\gapc\).
Only lower bounds on \(r_j\) and \(r_*\) are needed, so both
comparisons are one-sided, and every estimate holds for the fixed instance.

\begin{proof}[Proof of Lemma~\ref{lem:gap-bound}]
Put \(S:=\sum_{j=1}^Np_j^2\).  Every deficit in~\eqref{eq:gap} is at most
\(\Gamma\), since \(r_j,r_*\ge0\) and \(q_j,c\le1\); hence \(\gapc\le\Gamma<1\).
If \(p^{\max}>1/2\), then \(5S\ge5(p^{\max})^2>1\), and there is nothing to
prove.  Assume \(p^{\max}\le1/2\).  The second inequality
in~\eqref{eq:gap-bound} follows from \(p_j^2\le p^{\max}p_j\).

Fix \(t\in[0,1]\), and write
\[
    a_k:=(t-T_k)_+\in[0,1],
    \qquad
    m_k:=-\log(1-p_k)\ge p_k.
\]

\emph{Finite hazard.}  Put \(q_{N+1}:=c\).  The relation
\(q_{k+1}=q_k(1-p_k)\) partitions \([c,1]\) into the intervals
\(I_k:=[q_{k+1},q_k]\), and \(I_k\) has \(dq/q\)-mass \(m_k\).  Since
\(D(x)\ge x(1-\log x)\ge x\) for \(0<x\le1\),
definition~\eqref{eq:ordinary-threshold} gives, for \(q\in I_k\),
\[
    0\le T(q)-T(q_k)
    =\int_q^{q_k}\frac{dx}{D(x)}
    \le\int_{q_{k+1}}^{q_k}\frac{dx}{x}
    =m_k.
\]
Since \(x\mapsto(t-x)_+\) is \(1\)-Lipschitz, \((t-T(q))_+\ge a_k-m_k\) on
\(I_k\).  Integrating against \(dq/q\) over \(I_k\), and using \(p_k\le m_k\),
gives
\(p_ka_k\le m_ka_k\le\int_{I_k}(t-T(q))_+\,dq/q+m_k^2\).  Summing over \(k\),
\begin{equation}
    \sum_{k=1}^{N}p_k(t-T(q_k))_+
    \le
    \Haz_c(t)+\sum_{k=1}^Nm_k^2.
    \label{eq:hazard-riemann-sum}
\end{equation}

\emph{Survival product.}  For \(0\le x\le1/2\),
\(\log(1-x)\ge-x-x^2\).  Apply this with \(x=p_ka_k\le1/2\), then use
\eqref{eq:hazard-riemann-sum} and \(m_k\le p_k/(1-p_k)\le2p_k\):
\[
    \log\prod_{k=1}^N(1-p_ka_k)
    \ge-\sum_{k=1}^Np_ka_k-\sum_{k=1}^Np_k^2
    \ge-\Haz_c(t)-\sum_{k=1}^N(m_k^2+p_k^2)
    \ge-\Haz_c(t)-5S.
\]
Since \(e^{-x-y}\ge e^{-x}-y\) for \(x,y\ge0\), this gives
\begin{equation}
    \prod_{k=1}^{N}
      \bigl(1-p_k(t-T_k)_+\bigr)
    \ge
    e^{-\Haz_c(t)}-5S,
    \qquad 0\le t\le1.
    \label{eq:product-to-survival}
\end{equation}

\emph{Coefficients.}  Every factor of the product lies in \([0,1]\), so
dropping the factor \(k=j\) can only increase it, and
\eqref{eq:product-to-survival} also bounds the product over \(k\ne j\)
in~\eqref{eq:finite-ordinary-coefficient}.  Since \(N\ge1\), we have
\(c<1\).  Theorem~\ref{thm:J-negative} gives \(I\le1\)
(Section~\ref{sec:special-boundary}), so Lemma~\ref{lem:special-feasibility}
gives \(0\le T(c)\le T_*(c)\le1\); hence the factor \(1-(t-T_*(c))_+\) also lies in
\([0,1]\) for \(t\in[0,1]\).  Substituting~\eqref{eq:product-to-survival}
into~\eqref{eq:finite-ordinary-coefficient}--\eqref{eq:finite-special-coefficient}
and comparing with
\eqref{eq:continuous-ordinary-coefficient}--\eqref{eq:continuous-special-coefficient}
gives, for every \(j\),
\[
    r_j\ge r_c(q_j;T_*(c))-5S,
    \qquad
    r_*\ge r_c^*(T_*(c))-5S.
\]
Since \(c\le q_j\le1\), Lemma~\ref{lem:continuous-coefficients} gives
\(r_j\ge\Gamma q_j-5S\) and \(r_*\ge\Gamma c-5S\); that is, \(\gapc\le5S\).
\end{proof}

\section{Transfer to the original model}
\label{sec:original-transfer}

This section transfers the guarantee of Theorem~\ref{thm:fib-main} from the
BPS model to the original IID-plus-special model.  We replace each ordinary
item by a block of rare Bernoulli atoms indexed by its value levels.  In the
BPS model every atom has its own arrival time, so the atoms of a block arrive
separately, whereas in the original model they arrive together.  At the atom
level this is an \(\varepsilon\)-small representation, a regime in which
time-based continuous analysis is effective~\cite{liu2021variable}.  Three
observations show that the BPS model keeps the relevant structure of the
original problem.  First, in the bounded sparse regime an ordinary item
exceeds \(1\) only with probability \(O(1/n)\), so the total activation mass
of its block, and hence every atom probability, is small.  Second, ordering
the atoms globally by value level gives higher levels priority, so the
highest-priority active atom carries the largest realized rounded value.
Third, two or more active atoms from one item require several rare
activations, so such collisions are a lower-order event.

Section~\ref{sec:rounding-atomization} rounds the values and represents each
rounded item by a block of independent Bernoulli atoms, preserving the
prophet benchmark up to the rounding error.
Section~\ref{sec:online-pullback} constructs an online simulation of
\(\mathcal A^{\BPS}\) from the observed original items.  Matching the block
distributions alone is not enough: the simulation must use only information
available at each arrival.  Conditioning on the observed value provides a
legal implementation, and bounding collisions within blocks limits the
additional loss to \(O(1/n)\).

\subsection{Rounding and atomization}
\label{sec:rounding-atomization}

Assume \(n>2L\) and set \(\delta:=1/n\). Round values above \(1\)
downward to the grid and replace values at most \(1\) by \(1\) in the
auxiliary representation:
\[
    \widetilde X_i
    :=
    \begin{cases}
        1, & X_i\le1,\\[1mm]
        1+\delta
        \left\lfloor\dfrac{X_i-1}{\delta}\right\rfloor,
        & X_i>1.
    \end{cases}
\]
Then, pathwise,
\begin{equation}
    0\le
    \max\{1,X_1,\ldots,X_n\}
    -\max_{1\le i\le n}\widetilde X_i
    \le\delta.
    \label{eq:rounding-loss}
\end{equation}

Write the support of \(\widetilde X_1\) as
\[
    1=\widehat v_0<\widehat v_1<\cdots<\widehat v_k,
    \qquad
    s_r:=\Prob(\widetilde X_1\le \widehat v_r).
\]
Here \(k\) is the number of rounded value levels above \(1\), and \(s_k=1\).
If \(k=0\), accepting the special item suffices since
\(\OPT\le1+\delta\) by \eqref{eq:rounding-loss}. Hence assume \(k\ge1\).
For each original item \(i\), introduce independent Bernoulli atoms
\begin{equation}
    B_{i,r}:=\widehat v_rZ_{i,r},
    \qquad
    Z_{i,r}\sim\Ber(\beta_r),
    \qquad
    \beta_r:=1-\frac{s_{r-1}}{s_r},
    \quad 1\le r\le k.
    \label{eq:block-atoms}
\end{equation}
All variables \(Z_{i,r}\) are mutually independent.

\begin{lemma}[Bernoulli atomization]
\label{lem:direct-atomization}
For every block \(i\),
\begin{equation}
    \max\left\{1,\max_{1\le r\le k}B_{i,r}\right\}
    \overset{d}{=}\widetilde X_i.
    \label{eq:atomization-identity}
\end{equation}
For all sufficiently large \(n\),
\begin{equation}
    \sum_{r=1}^{k}\beta_r\le\frac{2L}{n}.
    \label{eq:block-intensity}
\end{equation}
\end{lemma}

\begin{proof}
For \(1\le r\le k\),
\[
    \Prob\!\left(
      \max\{1,\max_\ell B_{i,\ell}\}\le \widehat v_{r-1}
    \right)
    =\prod_{\ell=r}^k(1-\beta_\ell)
    =\prod_{\ell=r}^k\frac{s_{\ell-1}}{s_\ell}
    =s_{r-1}.
\]
This proves \eqref{eq:atomization-identity}.  Moreover,
\[
    \sum_{r=1}^k\beta_r
    =\sum_{r=1}^k\frac{s_r-s_{r-1}}{s_r}
    \le\frac{1-s_0}{s_0}.
\]
By \eqref{eq:original-assumptions}, \(1-s_0\le L/n\); hence the last
quantity is at most \(2L/n\) for all large \(n\).
\end{proof}

Collect the atoms from all original blocks and let \(N\) denote their total
number, as in Section~\ref{sec:coefficients}.  Assign each pair \((i,r)\) one
global index \(j\) by decreasing value order, breaking equal-value ties by
increasing block label \(i\), and independently place these atoms and the
special item in a uniformly random arrival order.  The pair \((i,r)\)
contributes one atom with
activation probability \(\beta_r\), active value \(\widehat v_r\), and block label
\(i\); after global indexing, these are the \(p_j\) and \(v_j\) of
Section~\ref{sec:coefficients}.  Since
\(\max\{1,\max_{i,r}B_{i,r}\}
=\max_i\max\{1,\max_rB_{i,r}\}\) pathwise,
Lemma~\ref{lem:direct-atomization} gives
\begin{equation}
    \OPT^{\FIB}
    =\E\!\left[\max_{1\le i\le n}\widetilde X_i\right].
    \label{eq:rounded-benchmark-identity}
\end{equation}
Since \(H\ge1\), every reward is at most \(H\), and
\[
    \sum_{i=1}^n\sum_{r=1}^{k}\beta_r\le2L,
    \qquad
    \max_{i,r}\beta_r\le\frac{2L}{n},
    \qquad
    \sum_{i=1}^n\sum_{r=1}^{k}\beta_r\widehat v_r
    \le2LH.
\]
Thus, in the
notation of~\eqref{eq:fib-assumptions}, \(\Lambda\le2L\),
\(p^{\max}\le2L/n\), and \(\Vbd\le2LH\).

\subsection{Online pullback}
\label{sec:online-pullback}

We first describe the online rule using conditional sampling at each
ordinary arrival. We then couple its completed blocks with the BPS
instance and compare rewards when no block has multiple active atoms.

Apply the equivalent clock representation from
Section~\ref{sec:coefficients} also to the original random order.  Below,
``arrival time'' means the private clock attached to an observed arrival.
Before any arrival, independently sample a random ordering of the labels
\(1,\ldots,n\), and assign these labels successively to the ordinary arrivals.
Since the ordinary values are iid, the resulting labeled values are still
independent with common law \(F\).  Thus the algorithm need not observe an
external item label.

Let \(\mathbf B_i:=(B_{i,1},\ldots,B_{i,k})\).  The pullback algorithm uses the
same opening-time rule directly on the original arrivals.  When ordinary item
\(i\) arrives at time \(t\), round its value.  If the observed rounded value is
\(y\), sample a completed block
\(\mathbf C_i=(C_{i,1},\ldots,C_{i,k})\), using fresh private randomness
independently across blocks, from
\begin{equation}
    \mathbf C_i
    \sim
    \mathcal L\!\left(
      \mathbf B_i\ \middle|\
      \max\{1,\max_rB_{i,r}\}=y
    \right).
    \label{eq:conditional-completion}
\end{equation}
Let \(A_i:=\#\{r:C_{i,r}>0\}\).  If \(A_i=1\), let \(j\) be the global index of
the unique active atom in this block; accept item \(i\) exactly when
\(t\ge T(q_j)\).  If \(A_i=0\) or \(A_i\ge2\), reject item \(i\).  When the
special item arrives at time \(t\), accept it exactly when
\(t\ge T_*(c)\), where \(c=s_0^n\) is the probability that all BPS atoms
are inactive after rounding, which may exceed \(F(1)^n\).  Every rule is applied only while no item has yet been
accepted, and the algorithm stops after its first acceptance.  Equivalently,
this simulates \(\mathcal A^{\FIB}\) but discards every block containing more
than one active atom.

\begin{lemma}[Pullback loss]
\label{lem:pullback}
For all sufficiently large \(n\), the resulting algorithm \(\mathcal A\) is
online and satisfies
\begin{equation}
    \ALG(\mathcal A)
    \ge\ALG^{\FIB}(\mathcal A^{\FIB})-\frac{2HL^2}{n}.
    \label{eq:pullback-loss}
\end{equation}
\end{lemma}

\begin{proof}
The completion \eqref{eq:conditional-completion} is sampled only when item
\(i\) arrives, so the algorithm is online.  By
\eqref{eq:atomization-identity}, for every block state \(b\),
\[
    \Prob(\mathbf C_i=b)
    =\sum_y\Prob(\widetilde X_i=y)
       \Prob\!\left(
         \mathbf B_i=b\ \middle|\
         \max\{1,\max_rB_{i,r}\}=y
       \right)
    =\Prob(\mathbf B_i=b).
\]
The independence of the original items and of the completion randomness
therefore gives the independent product law of the Bernoulli blocks.

Set
\[
    \mathcal E:=\{A_i\le1\text{ for every }i\}.
\]
Construct the two processes on one probability space.  Conditional on the
completed blocks, if \(A_i=1\), give the unique active atom the clock time of
item \(i\), and give all inactive atoms fresh independent
uniform times.  If \(A_i\ne1\), give all atoms fresh independent uniform
times.  Since the original clock times are themselves independent uniform
and independent of the completed blocks, the resulting atom times have
exactly the independent uniform law of the BPS model.  Couple the two special
arrivals identically.  On \(\mathcal E\), the BPS algorithm and the pullback
algorithm see the same active ordinary atoms and the same special item at the
same times; inactive atoms are irrelevant.  Hence their decisions agree.  If
they accept the special item, the two rewards are equal.  If they accept the
atom of value \(\widehat v_r\) from block \(i\), then
\[
    X_i\ge\widetilde X_i=\widehat v_r,
\]
so the pulled-back reward is no smaller.  Writing \(R^{\rm orig}\) and
\(R^{\FIB}\) for the coupled rewards, we have pathwise
\[
    R^{\rm orig}
    \ge R^{\FIB}-H\,\mathbf 1_{\mathcal E^c}.
\]

It remains to bound collisions.  By \eqref{eq:block-intensity},
\[
    \Prob(A_i\ge2)
    \le\E\binom{A_i}{2}
    =\sum_{r<s}\beta_r\beta_s
    \le\frac12\left(\sum_r\beta_r\right)^2
    \le\frac{2L^2}{n^2}.
\]
Hence \(\Prob(\mathcal E^c)\le2L^2/n\).  Taking expectations in the preceding
pathwise inequality proves \eqref{eq:pullback-loss}.
\end{proof}

\begin{proof}[Proof of Theorem~\ref{thm:main}]
By \eqref{eq:rounding-loss} and \eqref{eq:rounded-benchmark-identity},
\(\OPT^{\FIB}\ge\OPT-\delta\).  For the atomized BPS instance, let \(\gapc\)
be the coefficient gap in \eqref{eq:gap}.  Lemma~\ref{lem:pullback},
\eqref{eq:coefficient-identity}, \eqref{eq:gap}, and
\(\sum_jp_jv_j\le2LH\) give
\[
    \ALG(\mathcal A)
    \ge
    \Gamma\OPT
    -\Gamma\delta
    -(1+2LH)\gapc
    -\frac{2HL^2}{n}
    \ge\Gamma\OPT-\frac Cn,
\]
where
\(C\) depends only on \(L\) and \(H\): here \(\delta=1/n\), and
Lemma~\ref{lem:gap-bound} with \(\Lambda\le2L\) and \(p^{\max}\le2L/n\) gives
\(\gapc\le20L^2/n\), so one can take \(C=\Gamma+2HL^2+20L^2(1+2LH)\).
Since \(\OPT\ge1\), the last additive error is a multiplicative
\(C/n\) error, proving \eqref{eq:main-guarantee}.
\end{proof}

\section{\texorpdfstring{Boundary inequality: verification}{Boundary inequality: verification}}
\label{sec:boundary-note}

This section describes the computer-assisted verification of \(\Jc(c)<0\)
required by Theorem~\ref{thm:J-negative}. By
Lemma~\ref{lem:boundary-equivalence}, this supplies the remaining boundary
condition for the continuous coefficients. We first change variables to
obtain a unique scalar root and a numerically stable expression for \(\Jc\).
We then describe how Taylor bounds, interval arithmetic, and tail estimates
cover the whole parameter range.

Set
\[
    s:=-\log c,
    \qquad
    y:=s\bigl(1-x(c)\bigr),
    \qquad 0<y<s.
\]
Equation \eqref{eq:x-root} becomes
\begin{equation}
    d(e^y-1)=(s-y)e^{-s}.
    \label{eq:y-root}
\end{equation}
The left side is strictly increasing in \(y\), while the right side is
strictly decreasing, so \eqref{eq:y-root} defines a unique \(y=y(s)\).
After the change of variables \(q=e^{-w}\), substituting
\eqref{eq:y-root} into \eqref{eq:J} gives the numerically stable identity
\begin{equation}
    \Jc(e^{-s})
    =
    \int_0^s\frac{dw}{1+w+de^w}
    -1
    +\frac1s\log\!\left(
      \frac{(1+s)e^{y(s)}-1-y(s)}{s}
    \right).
    \label{eq:J-stable}
\end{equation}

\begin{proof}[Computer-assisted proof of Theorem~\ref{thm:J-negative}]
Fix \(\Gamma=0.72228181114\), interpreted as an exact rational.
We prove the inequality by the following finite verification.\footnote{The
verification command is \texttt{python3 -B verify.py single} in the
\href{https://github.com/JiaSalixYe/prophet-secretary-one-special-item-certificates/tree/42449da1f143e47f0b0c40112f5024fdbe01aac8}{certificate repository}
(revision \texttt{42449da}).}  Monotonicity in \eqref{eq:y-root} encloses
\(y(s)\) by checking opposite residual signs.  We enclose the integral
in \eqref{eq:J-stable} and its derivatives with explicit remainder bounds;
all numerical bounds are rounded outwards.

Locally write \(F(s)=\Jc(e^{-s})\) and let \(\mu>0\) denote a lower
bound on \(-F''(s)\) on the interval under consideration.  We divide the positive axis into the
ranges in Table~\ref{tab:J-ranges}.  The two endpoint ranges admit direct
estimates; on the remaining intervals we bound the value or derivatives
of \(F\).

\begin{table}[ht]
\centering
\begin{tabular}{ll}
\hline
Range of \(s\) & Sufficient estimate\\
\hline
\((0,0.01]\) & Root bounds and \(\log(1+x)\le x\) give \(F<0\).\\
\([0.01,0.43056]\) & Series bounds give \(F''\le-\mu<0\); endpoint bounds give \(F<0\).\\
\([0.43056,0.43057]\) & Root and integral enclosures give the same concavity test.\\
\([0.43057,0.7]\) & \(F''<0\) and \(F'(0.43057)<0\).\\
\([0.7,4]\) & \(F'<0\) on every subdivision interval.\\
\([4,12]\) & A negative upper bound for \(F\) on each whole interval.\\
\([12,\infty)\) & Integral monotonicity and an analytic tail bound give \(F<0\).\\
\hline
\end{tabular}
\caption{Estimates used to prove \(F(s)<0\). Adjacent ranges include their shared endpoints.}
\label{tab:J-ranges}
\end{table}

Here the concavity test on \([a,b]\) is
\[
 F(s)\le F(b)+F'(b)(s-b)-\frac\mu2(s-b)^2
 \le F(b)+\frac{\max\{-F'(b),0\}^2}{2\mu}<0.
\]
Thus it bounds the entire interval, including a possible interior maximum.
The derivative tests propagate the already negative value at the left endpoint.

The endpoint ranges admit direct estimates.  Put
\(E_1(x)=(e^x-1)/x\) and \(E_2(x)=(e^x-1-x)/x^2\), with their
continuous values at zero.  The root equation gives \(0<y/s\le\Gamma\).
For \(0<s\le S=0.01\), positivity of their Taylor coefficients and
\(\log(1+x)\le x\) yield
\[
 F(s)\le\Gamma S-1+\Gamma E_1(S\Gamma)+\Gamma^2E_2(S\Gamma)<0.
\]
For the other endpoint, \(y\le se^{-s}/d\) and
\(e^y-1\le se^{-s}/d\) give, for \(s\ge S=12\),
\[
 F(s)\le\int_0^\infty\frac{dw}{1+w+de^w}-1
             +(2+1/S)e^{-S}/d<0.
\]
The integral is bounded by left rectangles on \([0,S]\) and the tail
\(e^{-S}/d\); positive series with geometric remainder bounds suffice
for the small-endpoint estimate.

To bound the derivatives on \([0.01,0.43056]\), we expand the root
\(y(s)\) at zero.  Differentiating \eqref{eq:y-root} gives
\[
 (1+de^s+s-y)y'=1-s+y,\qquad y(0)=0.
\]

Equating coefficients determines the series for \(y\), and hence for
\(F\), using rational arithmetic.  The following bounds justify truncation.
For \(u=y/s\), the root equation becomes
\(u=(1+de^sE_1(su))^{-1}\); denote this map by \(\Psi\).
Use the norm \(\|\sum f_ks^k\|_R=\sum|f_k|R^k\), with
\(R>0.43056\).  For a rational polynomial \(P\), verify on
\(\|u-P\|_R\le\rho\) that \(\Psi\) is well defined, has Lipschitz
constant \(\kappa<1\), and
\(\|\Psi(P)-P\|_R\le(1-\kappa)\rho\).
The contraction theorem then gives the analytic root in this ball.
Its constant term is \(\Gamma\); real-root uniqueness identifies it with
\(y(s)/s\).  The bounds use absolute power series, with inverses evaluated
by a geometric series about their nonzero constant term.

It remains to justify the logarithm in \eqref{eq:J-stable}.
Let \(U=\|P\|_R+\rho\) and
\(C=U+(1+R)U^2E_2(RU)\).  The finite checks
\[
 RC<1,\qquad \Delta:=1+d-R-d(e^R-1)>0
\]
suffice: the logarithm argument is
\(1+s[u+(1+s)u^2E_2(su)]\), whose difference from one has norm at
most \(RC\), while \(\Delta\) bounds the integral denominator away
from zero.  The logarithm divided by \(s\) has a removable singularity,
and \(F\) has norm at most
\(M:=R/\Delta+1-\log(1-RC)/R\).
Thus, if \(F_N\) is its Taylor polynomial of degree \(N\), Cauchy's
estimate gives
\[
 |F^{(j)}(s)-F_N^{(j)}(s)|
 \le \frac{M}{R^j}\sum_{k>N}\frac{k!}{(k-j)!}(s/R)^{k-j},
 \qquad j=2,3,\quad N\ge3,\quad 0\le s<R.
\]
The tail is a differentiated geometric series.  Combining it with the
exact coefficients bounds the derivatives on each whole interval used
in Table~\ref{tab:J-ranges}.

On the remaining compact intervals, implicit differentiation of
\eqref{eq:y-root} and outward-rounded root enclosures bound the derivatives.
For the integral, composite Simpson quadrature with an even number of panels and mesh width \(h\) has
error at most \(sh^4\sup|f^{(4)}|/180\), where
\(f(w)=(1+w+de^w)^{-1}\); the derivative bound is obtained by interval
arithmetic on the same subdivisions.  Monotone left rectangles also give
upper integral bounds.  These enclosures reduce each estimate in
Table~\ref{tab:J-ranges} to finitely many interval inequalities.

Evaluating these bounds with outward rounding verifies all the estimates
in Table~\ref{tab:J-ranges}.  Since the ranges cover \((0,\infty)\),
we obtain \(F(s)<0\) for every \(s>0\), as required.
\end{proof}

\section*{Acknowledgments}
We are grateful to Zhihao Gavin Tang for sharing his unpublished notes
on the prophet secretary problem with one special item. Our
single-threshold construction builds on his analysis. In particular,
his notes derive the ordinary opening curve in~\eqref{eq:ordinary-threshold}
and identify the two boundary conditions~\eqref{eq:ordinary-boundary}
and~\eqref{eq:special-boundary}.

\appendix
\section{Asymptotically optimal two-threshold policies}
\label{app:two-threshold}

This appendix proves Theorem~\ref{thm:tt-main}.
We extend the deterministic-special-item model of
Section~\ref{sec:constant-special-item} to all integrable iid inputs, without
\eqref{eq:original-assumptions}, using two ordinary opening curves.
Write \(\Gopt\) for the optimal asymptotic ratio, distinct from the
single-threshold constant \(\Gamma\) in the main text.

\subsection{\texorpdfstring{Notation and roadmap}{Notation and roadmap}}
\label{app:tt-model}

We use the notation of Section~\ref{sec:optimal-ratio}: \(\OPT_n\),
\(\operatorname{ONL}_n\), legal inputs, the ratios \(\Gamma_n(c)\) and
\(\Gamma_n\) in \eqref{eq:tt-values}, the quantile coordinate \(q\) in
\eqref{eq:tt-quantile}, and the two-threshold policies of
Definition~\ref{def:two-threshold}.

Section~\ref{app:tt-poisson} defines \(\Gopt\) as the infimum of the optimal
online-to-prophet ratio over inputs to an auxiliary Poisson model, allowing a different
policy for each input. Section~\ref{app:tt-direct-common} uses LP duality
to show that, for each fixed \(\lambda=-\log c>0\) and each positive
tolerance, one two-threshold policy guarantees the worst-input ratio at
that parameter up to the given tolerance on every value profile.
It then states the two model comparisons needed in the original problem.
Section~\ref{app:tt-curve-details} proves the common-policy lemmas.
Section~\ref{app:tt-transfer} proves the model comparisons and uses them
to establish the original-model guarantee and the matching hard inputs.
Section~\ref{app:tt-numerical} evaluates the constant defined by
\eqref{eq:tt-gamma-variational}.
Appendix~\ref{app:refinements} gives the finite-count refinement and
an alternative value-free formulation.

\subsection{An auxiliary model defining the common constant}
\label{app:tt-poisson}

Fix \(0<c<1\). In the finite model, the largest of the \(n\) ordinary ranks
in \eqref{eq:tt-quantile} is uniform. Thus for \(c\le q\le1\), the
probability that no rank exceeds \(q\) is \(q\). To preserve this identity
in a Poisson model, the mean number of marks above \(q\) must be
\(-\log q=\int_q^1 ds/s\). We therefore use intensity \(dt\,dq/q\) on
\([0,1]\times[c,1]\). The mean ordinary point count is
\(\lambda=-\log c\), distinct from the sparsity bound \(L\). Explicitly, sample a
Poisson number of points of mean \(\lambda\), then independent uniform times and
independent marks with density \(1/(\lambda q)\).  Add an independent uniform special
time with value \(a\ge0\).  The algorithm sees only past arrivals; it does not
know the total point count or the future special time.
For a finite input \((F,a)\) with \(F(a)^n=c\), an ordinary item of rank
\(q>c\) has value \(v(q)=F^{-1}(q^{1/n})\) almost surely by
\eqref{eq:tt-quantile}. In the auxiliary model, we allow any nondecreasing
integrable \(v\ge a\) on \([c,1)\) and assign value \(v(q)\) to mark \(q\).
The endpoint \(q=1\) has probability zero.
With probability \(c\) there is no ordinary point. For \(c<q\le1\), the
probability that at least one mark occurs and all marks are at most \(q\)
is \(q-c\). Hence the prophet reward is
\begin{equation}
 \OPT=ca+\int_c^1v(q)dq.
 \label{eq:tt-common-opt}
\end{equation}
Call such a profile \((a,v)\) admissible if \(0<\OPT<\infty\), and write
\(\operatorname{ONL}_{\rm P}\) for its optimal online reward.
For any finite size \(n\), the canonical ordinary input that is zero for
\(U^n\le c\) and \(v(U^n)\) otherwise has exactly the same prophet reward.
A policy can use the marks even when only values are revealed: on seeing
a value, draw its quantile from its conditional law by
\eqref{eq:tt-quantile}, using the current input distribution and fresh
randomness. Independence across items preserves the joint law of values
and marks, hence also the reward of any marked policy.
Replacing ordinary values at most \(a\) by zero preserves the prophet and
cannot increase the optimum; a lower-bound rule ignores those values.
Marked ties at \(a\) do not change the infima. Raise the special value by
\(\eta\) and every ordinary value with \(q>c\) by \(2\eta\), keeping the
ordinary values with \(q\le c\) at zero.
Writing \(F_\eta\) for the perturbed finite ordinary distribution, we have \(F_\eta(a+\eta)^n=c\) exactly; the
prophet and every marked policy's selected reward change by at most
\(2\eta\).  The same bound holds in the auxiliary model.  Let
\(\eta\downarrow0\).  Zeroing therefore bounds the original input infimum
from below by the marked canonical infimum; separation gives the reverse
bound in the limit.  The two infima agree, including zero special values
by approximation.

\paragraph{The dynamic program for the optimal online reward.}
Let \(V_0(\tau)\) be the optimal future reward with remaining time \(\tau\)
after rejecting the special item, and \(V_1(\tau)\) the corresponding reward
when it is still unseen.  At clock time \(t\), the remaining time is
\(\tau=1-t\).  Independent increments and the conditional uniform
special time imply
\[
 V_1'(\tau)=\int_c^1(v(q)-V_1(\tau))_+\frac{dq}{q}
       +\frac{\max\{a,V_0(\tau)\}-V_1(\tau)}{\tau}.
\]
With \(W(\tau)=\tau V_1(\tau)\), the singular term cancels, yielding
\begin{equation}
 \begin{aligned}
 V_0'(\tau)&=\int_c^1(v(q)-V_0(\tau))_+\frac{dq}{q},\\
 W'(\tau)&=\max\{a,V_0(\tau)\}
       +\int_c^1(\tau v(q)-W(\tau))_+\frac{dq}{q},\\
 V_0(0)&=W(0)=0.
 \end{aligned}
 \label{eq:tt-dp}
\end{equation}
The right sides are globally Lipschitz in the state variables, with integrable
forcing.  The initial-value problem has a unique solution;
\(W'(0)=a\) gives \(V_1(0+)=a\).
For bounded \(v\), these equations follow by conditioning on the next short
time interval and comparing acceptance with continuation.  Truncation to
\(\min(v,R)\), \(R\ge a\), extends the derivation: the expected omitted total
value \(\int_c^1(v-R)_+dq/q\) tends to zero and controls both optimal rewards
and equation solutions.  Thus \(W(1)=\operatorname{ONL}_{\rm P}\), and
\(0\le W(1)\le\OPT\).  An optimal deterministic rule needs only time, current
mark, and special state.

\paragraph{Variational characterization of \(\Gopt\).}
Define
\begin{equation}
 G(\lambda)=\inf_{a,v}\frac{W(1)}{ca+\int_c^1v(q)dq},\qquad
 \Gopt =\inf_{\lambda>0}G(\lambda),
 \label{eq:tt-G}
\end{equation}
Here the first infimum has positive finite denominator.  Equivalently,
writing \(W_{\lambda,a,v}\) for the unique solution of
\eqref{eq:tt-dp} at these parameters,
\begin{equation}
 \boxed{
 \Gopt=
 \inf_{\lambda>0}\ \inf_{\substack{a\ge0,\ v\ge a\\v\text{ nondecreasing}}}
 \frac{W_{\lambda,a,v}(1)}
 {e^{-\lambda}a+\displaystyle\int_{e^{-\lambda}}^1v(q)\,dq}.
 }
 \label{eq:tt-gamma-variational}
\end{equation}
The profile \(v:[e^{-\lambda},1)\to[a,\infty)\) is integrable, and the
denominator is required to be nonzero.  Thus \(W\) is determined by the
initial-value problem for the dynamic program, not an additional optimization variable.
This is the exact variational problem underlying the numerical value in
Section~\ref{app:tt-numerical}; the common-policy and transfer arguments
below prove that it is also the original model's optimal asymptotic ratio.

For \(a>0\), scaling all values by \(1/a\) preserves the ratio.  For \(a=0\), first increase
the special value by \(\eta\) and ordinary values by \(2\eta\); rewards and
prophet values change by at most \(2\eta\).  Scale each perturbed input to
special value one, preserving its ratio, and then let \(\eta\downarrow0\).
Thus restricting to \(a=1\) leaves the infimum unchanged.

\subsection{From the strategy LP to a common two-threshold policy}
\label{app:tt-direct-common}\label{app:tt-limit}

The value \(G(\lambda)\) allows a different optimal rule for each input.
We now show that one pair of curves approaches this guarantee on all inputs
at the same \(c=e^{-\lambda}\). We first formulate an LP for finitely many
rank classes and opening times, then show how its layer guarantees yield
continuous curves and state how these curves transfer to finite inputs.

\paragraph{Decomposing values into layers.}
Fix class boundaries \(c=\widetilde q_0<\cdots<\widetilde q_J=1\).
The boundaries lie on the mark scale \(q=U^n\) of
\eqref{eq:tt-quantile}. In the finite model,
\[
 q\le\widetilde q_j\quad\Longleftrightarrow\quad U\le\widetilde q_j^{1/n}.
\]
Thus \(\widetilde q_j^{1/n}\) is the probability that one ordinary mark is
at most the boundary, and \(\widetilde q_j\) is the probability that all
\(n\) ordinary marks are at most that same boundary.
An ordinary item in class \(j\) has mark in
\((\widetilde q_{j-1},\widetilde q_j]\) and value \(\widetilde v_j\), where
\(\widetilde v_0=a\le\widetilde v_1\le\cdots\le\widetilde v_J\).
View each item value as a sum of layers. Selecting any item collects layer
zero, worth \(a\). Selecting an ordinary item of class \(k\) also collects
layers \(1,\ldots,k\), with layer \(j\) worth
\(\widetilde v_j-\widetilde v_{j-1}\). Thus layer \(j\ge1\) is available
exactly when an ordinary item of class \(j\) or higher arrives, even when
the value increment is zero. By Section~\ref{app:tt-poisson}, this event
has probability \(1-\widetilde q_{j-1}\).

\paragraph{Ordered class rules.}
On this partition a deterministic two-threshold rule is a tuple
\[
 \pi=\bigl((T_{0,j})_{j=1}^J,(T_{1,j})_{j=1}^J,\widetilde T_*\bigr)
 \in[0,1]^{2J+1}.
\]
Until it accepts, the rule accepts a class-\(j\) ordinary arrival at time
\(t\) exactly when \(t\ge T_{i,j}\), where \(i=1\) if the special item
is unseen and \(i=0\) if it has been rejected. It accepts the special
item exactly when \(t\ge\widetilde T_*\). The rule is ordered if
\(T_{i,j+1}\le T_{i,j}\) for \(j<J\) in both states and
\(T_{0,j}\le T_{1,j}\) for every class \(j\).

\paragraph{Layer payoffs.}
Scale values so that \(\OPT=1\). Write \(x_j\) for layer \(j\)'s share of
the prophet reward, and \(g_j(\pi)\) for the probability that a fixed rule
\(\pi\) observing class labels collects that layer given that it is available.
Layer zero is always available, so \(x_0=a\) and \(g_0(\pi)\) is the
probability that \(\pi\) selects any item. For \(1\le j\le J\),
\begin{equation}
\begin{aligned}
 x_j&=(\widetilde v_j-\widetilde v_{j-1})(1-\widetilde q_{j-1}),\\
 g_j(\pi)&=\frac{\Prob(\pi\text{ selects an ordinary item of class }j
                         \text{ or higher})}{1-\widetilde q_{j-1}} .
\end{aligned}
\label{eq:tt-layer-definitions}
\end{equation}
The same rule \(\pi\) acts on the same class-labeled arrivals for every value
profile, so changing the values leaves \(g_j(\pi)\) unchanged. Its expected reward
from layer \(j\) is \(x_jg_j(\pi)\). Summing over layers gives
\begin{equation}
 x_j\ge0,\qquad \sum_{j=0}^Jx_j=1,\qquad
 \ALG(\pi;x)=\sum_{j=0}^Jx_jg_j(\pi).
 \label{eq:tt-layer-core}
\end{equation}
Conversely, every such \(x\) specifies an input. Set \(a=x_0\) and
recover each successive value increment from \eqref{eq:tt-layer-definitions}.

\paragraph{The strategy LP and its value-layer dual.}
For an integer \(m\ge1\), let \(\mathcal P_m\) be the finite set of ordered class rules with opening
times in \(\{0,1/m,\ldots,1\}\). Before the first arrival, draw one rule
\(\pi\) with probability \(\alpha_\pi\) and follow it until stopping.
For a fixed input \(x\), its expected payoff is the weighted average on
the left below. Since every normalized layer vector is a legal class
profile, its worst-input payoff is
\[
 \min_{x\ge0,\,\sum_j x_j=1}
    \sum_{j=0}^J x_j\sum_{\pi\in\mathcal P_m}\alpha_\pi g_j(\pi)
 =\min_{0\le j\le J}\sum_{\pi\in\mathcal P_m}\alpha_\pi g_j(\pi).
\]
Indeed, the input can put all its weight on a minimizing layer.
Thus the primal (P) maximizes a lower bound subject to one constraint
per layer, all using the same distribution \(\alpha\). The dual (D)
chooses one input \(x\) and minimizes an upper bound subject to one
constraint per grid rule:
\begin{equation}
\begin{aligned}
 \mathrm{(P)}\quad \max_{\alpha,\gamma}\quad &\gamma\\
 \text{s.t.}\quad &\alpha_\pi\ge0\ (\pi\in\mathcal P_m),\qquad
                     \sum_{\pi\in\mathcal P_m}\alpha_\pi=1,\\
 &\sum_{\pi\in\mathcal P_m}\alpha_\pi g_j(\pi)\ge\gamma
                       \qquad(0\le j\le J);\\[2pt]
 \mathrm{(D)}\quad \min_{x,\gamma}\quad &\gamma\\
 \text{s.t.}\quad &x_j\ge0\ (0\le j\le J),\qquad \sum_{j=0}^Jx_j=1,\\
 &\sum_{j=0}^Jx_jg_j(\pi)\le\gamma\qquad(\pi\in\mathcal P_m).
\end{aligned}
\label{eq:tt-strategy-lp}
\end{equation}
The multiplier of the primal constraint for layer \(j\) is \(x_j\).
Because \(\gamma\) is free in (P), these multipliers sum to one;
the dual constraint for \(\pi\) weights its layer coefficients by this input. Both programs are
feasible and bounded, so finite LP duality equates their optimal values.

\paragraph{Removing the time grid.}
Fix the \(J\) rank classes. An optimal primal mixture already guarantees
the grid value on every layer: the algorithm draws a rule before the first
arrival. As the time grid is refined, the LP value approaches the infimum, over value profiles on this
partition, of the optimal online reward. The next lemma also gives a single set of
opening times with the same guarantee up to any prescribed error.
To obtain it, Section~\ref{app:tt-curve-details} adds a small reward per
observation. In the limiting mixture for the perturbed problem, all rules
of positive weight are optimal for the same input and agree almost surely
on when and what to select. Any one of them therefore inherits all the
layer guarantees, including those on layers of zero weight in that input.
Removing the bonus costs at most its rate times the expected number of
arrivals, which is \(1+\lambda\).
\begin{lemma}[One rule for all value layers]
\label{lem:tt-class-common}
Fix the class partition and let \(\gamma_m\) be the value of
\eqref{eq:tt-strategy-lp}. Then
\[
 \lim_{m\to\infty}\gamma_m=\inf_x\sup_\pi\ALG(\pi;x),
\]
where \(x\) ranges over normalized class profiles and \(\pi\) over all
legal online rules. For every \(\delta>0\), there is one deterministic
ordered rule \(\pi_0\) with
\(\min_{0\le j\le J}g_j(\pi_0)\ge\inf_x\sup_\pi\ALG(\pi;x)-\delta\).
\end{lemma}

Write \(\ALG_{\rm P}\) and \(\ALG_n\) for the expected rewards of the same
rule on the auxiliary input and its canonical finite counterpart, respectively.

\paragraph{Removing the rank grid.}
The class rule already runs on any mark \(q\): it uses only the class
containing \(q\). Replacing values within each class by their mean under
\(dq/q\) therefore preserves its expected reward. The factor
\(e^{-\Delta}\) below accounts for the change in the prophet benchmark.
The opening times are still step functions of rank. Smoothing each jump
by delaying ordinary acceptance costs at most another \(2s/c\) in the ratio.

\begin{lemma}[From step rules to continuous opening curves]
\label{lem:tt-extension}
Let \(\Delta=\max_j\log(\widetilde q_j/\widetilde q_{j-1})\).
For any ordered class rule \(\pi\) and \(0<s\le1/2\), there are
continuous nonincreasing curves \(T_0\le T_1\), with \(T_i(c)=1\)
and the same special opening time as \(\pi\), such that for every
admissible profile \((a,v)\) at this \(c\),
\[
 \frac{\ALG_{\rm P}}{\OPT}\ge
 e^{-\Delta}\min_{0\le j\le J}g_j(\pi)-\frac{2s}{c}.
\]
\end{lemma}

The partition is a choice in the construction. For any requested accuracy
a finite partition suffices, even for inputs with infinitely many values.

\begin{lemma}[One pair of curves for all value profiles]
\label{lem:tt-direct-common}
For every \(\lambda>0\) and \(\eta>0\), there are continuous nonincreasing
curves \(T_0\le T_1\), with \(T_i(c)=1\), and a special opening time
\(\widetilde T_*\), such that the same policy satisfies
\[
 \ALG_{\rm P}\ge(G(\lambda)-\eta)\OPT
\]
for every admissible value profile \((a,v)\) at \(c=e^{-\lambda}\).
\end{lemma}
\begin{proof}
Every normalized class profile is admissible in the definition of
\(G(\lambda)\). Hence Lemma~\ref{lem:tt-class-common} gives one rule
with \(g_j\ge G(\lambda)-\delta\) on every layer.
Lemma~\ref{lem:tt-extension} extends its guarantee to all integrable
profiles and smooths its opening curves. For maximum logarithmic class
width \(\Delta\) and smoothing parameter \(s\le1/2\), its guarantee is
at least \(e^{-\Delta}(G(\lambda)-\delta)-2s/c\).
For instance, equal spacing in \(\log q\) gives \(\Delta=\lambda/J\).
Choose \(J\) large enough and \(\delta,s>0\) small enough that
\(\delta+\lambda/J+2s/c\le\eta\).
Since \(G(\lambda)\le1\), the claimed bound follows uniformly over profiles.
\end{proof}

The reverse bound follows because any policy earns at most the optimal
online reward on each input.  Thus the preceding lemma proves, rather than
defines, the common-policy identity
\begin{equation}
 G(\lambda)=\sup_{T_0,T_1,\widetilde T_*}\inf_{a,v}
       \frac{\ALG_{\rm P}(T_0,T_1,\widetilde T_*;a,v)}{\OPT(a,v)},
 \label{eq:tt-common-value}
\end{equation}
where the supremum is over continuous ordered curves.  Attainment of the
supremum is not required.

\paragraph{From the auxiliary model to finite inputs.}
In the definition of \(G(\lambda)\), each value profile may use its own
optimal online rule. Identity~\eqref{eq:tt-common-value} shows that, for
fixed \(\lambda\) and any \(\eta>0\), we can instead choose the opening
curves before specifying the profile and guarantee \(G(\lambda)-\eta\)
on every profile. This settles the auxiliary problem. To obtain
Theorem~\ref{thm:tt-main}, we must transfer this guarantee uniformly
over finite inputs and bound what an arbitrary finite policy can gain
by using the remaining item count.

\begin{lemma}[Policy guarantees and optimal ratios for finite inputs]
\label{lem:tt-transfer}
For each \(\lambda>0\), the canonical finite and auxiliary inputs have the
same prophet reward.  Every fixed deterministic rule reading only time,
mark, and special state, and rejecting marks at most \(c=e^{-\lambda}\), satisfies
\begin{equation}
 \ALG_n\ge e^{-\lambda/n}\ALG_{\rm P}.
 \label{eq:tt-fixed-transfer}
\end{equation}
For every \(B,\eta>0\) and \(0\le c\le1\), one continuous two-threshold
policy, chosen for \(B,\eta,c\), satisfies for every \(n\ge1\) and every
legal input with \(F(a)^n=c\),
\[
 \ALG_n/\OPT_n\ge\Gopt-\eta-e^{-B}-B/n .
\]

For the optimal worst-input ratios, \(\Gamma_n(e^{-\lambda})\to G(\lambda)\)
as \(n\to\infty\) for each fixed \(\lambda>0\).
\end{lemma}

For the lower bound, \(c=F(a)^n\) can vary with \(n\); the factor
\(e^{-\lambda/n}\) in \eqref{eq:tt-fixed-transfer} need not tend to one
uniformly. Truncating low ranks caps the effective intensity at \(B\).
Taking \(B=\log n\) and \(\eta=1/n\) in the lemma gives the same curves
for every input at each \(n,c\), with ratio at least
\(\Gopt-(\log n+2)/n\).

For the upper bound, fix any \(\lambda>0\). Since \(\Gamma_n\) is the
infimum over all finite inputs,
\[
 \limsup_{n\to\infty}\Gamma_n
 \le \lim_{n\to\infty}\Gamma_n(e^{-\lambda})=G(\lambda).
\]
Taking the infimum over \(\lambda\) gives \(\Gopt\), the same constant as
in the lower bound. Section~\ref{app:tt-curve-details} proves the
common-curve construction. Section~\ref{app:tt-transfer} proves the
transfer lemma by comparing fixed rules and simulating finite policies,
then selects inputs approaching \(\Gamma_n\) to obtain the quantitative
hard-input bound in \eqref{eq:tt-main-upper}.

\subsection{Constructing a common pair of opening curves}
\label{app:tt-curve-details}

Use the partition and layer coefficients of
\eqref{eq:tt-layer-definitions}. Class \(j\) has ordinary arrival intensity
\(\lambda_j=\log(\widetilde q_j/\widetilde q_{j-1})\).

\paragraph{A small bonus to remove indifference.}
For \(\varepsilon>0\), give an additional reward \(\varepsilon\) for each
arrival observed up to and including selection, or up to the horizon if
nothing is selected.  Let \(N_{\rm obs}\) be this count; then
\(\E_\pi N_{\rm obs}\le\lambda+1\).  Define
\begin{equation}
 g_j^\varepsilon(\pi):=g_j(\pi)+\varepsilon\E_\pi N_{\rm obs},
 \qquad
 \Phi_\varepsilon(x):=\sup_\pi\sum_{j=0}^Jx_jg_j^\varepsilon(\pi).
 \label{eq:tt-bonus-definitions}
\end{equation}
Write \(g(\pi)=(g_j(\pi))_{j=0}^J\) and \(g^\varepsilon(\pi)=(g_j^\varepsilon(\pi))_{j=0}^J\).
The supremum ranges over all legal online rules for this fixed class law.
Because \(\sum_jx_j=1\), this adds the bonus only once to the reward.
It is a construction device; the final algorithm receives only the selected
value.  The following structural fact explains its use.

\begin{lemma}[Ordered optimal rules]
\label{lem:tt-bonus-order}
For every normalized profile \(x\) and \(\varepsilon>0\), the bonus problem
has an optimal deterministic rule \(\pi_x\) with class opening times
nonincreasing in \(j\), \(T_{0,j}\le T_{1,j}\), and one special opening time.
All optimal rules agree almost surely before stopping, and hence have the
same layer guarantees and expected observation count.
\end{lemma}

\begin{proof}[Proof of Lemma~\ref{lem:tt-bonus-order}]
\emph{Idea.} The observation bonus makes both continuation values
strictly increasing in the remaining time.  Each acceptance test therefore
switches at most once, which gives ordered opening times and makes
indifference a null event.

For this stopping problem, let \(V_{0,\varepsilon}(\tau)\) and
\(V_{1,\varepsilon}(\tau)\) be the two continuation rewards, including future
bonuses.  Both are strictly increasing in the remaining time \(\tau>0\).
Indeed, for \(0<\tau_1<\tau_2\), put \(p=\tau_1/\tau_2\), retain each
ordinary point independently with probability \(p\), and run the shorter
policy at virtual time \(pt\) when the actual time is \(t\).
The retained points and the special time, both rescaled by \(p\), have
exactly the shorter-horizon law; this simulation uses no future information.
If its virtual stopping time is \(\sigma\in(0,\tau_1]\), with the horizon
used when no item is selected, the independent deleted points contribute
an extra expected bonus \(\varepsilon(1-p)\lambda\E[\sigma]/p>0\).
The same argument applies without the special item.
Ignoring the special item also gives
\[
 V_{1,\varepsilon}(\tau)>V_{0,\varepsilon}(\tau):
\]
the ordinary-only policy earns an extra special observation bonus with
positive probability, at least on the event that the special arrives before
any ordinary point.  Optimal policies need not terminate without a selection
before the horizon, since continued observations have nonnegative rewards.

At an ordinary arrival the current observation bonus has already been
collected, so acceptance compares \(\widetilde v_j\) with \(V_{0,\varepsilon}\) or
\(V_{1,\varepsilon}\).  Special acceptance compares \(a\) with
\(V_{0,\varepsilon}\).  The dynamic programming principle, as in
\eqref{eq:tt-dp}, gives an optimal deterministic time-and-state rule.
Strict monotonicity gives ordered opening times for all ordinary classes
and one special opening time.  For each class and state, indifference can
occur at most at one time, hence at a null event.  All optimal rules therefore
make the same decisions almost surely on histories reached before stopping.  Ties between different class values
cause no difficulty: their indifference times are still isolated.

\end{proof}

\paragraph{Applying duality to the augmented payoffs.}
Use the finite time grid of \eqref{eq:tt-strategy-lp} and replace
each entry \(g_j(\pi)\) by \(g_j^\varepsilon(\pi)\).
\begin{lemma}[The time-grid limit with an observation bonus]
\label{lem:tt-lp-limit}
As \(m\to\infty\), the common value in \eqref{eq:tt-strategy-lp} for the augmented payoff table on \(\mathcal P_m\) converges to
\(\min_x\Phi_\varepsilon(x)\).  The minimum is attained, and a finite
mixture of ordered rules guarantees this value on every augmented layer
\(g_j^\varepsilon\).
\end{lemma}
\begin{proof}[Proof of Lemma~\ref{lem:tt-lp-limit}]
The ordered opening times form a compact subset of \([0,1]^{2J+1}\).
The augmented layer vector \(g^\varepsilon(\pi)\) is continuous in the
opening times.  Indeed, couple the same Poisson points and special time.
Almost surely there are finitely many arrivals and none equals a limiting
opening time, so all decisions eventually agree.  Selection indicators are
bounded, and the observation count is dominated by the integrable total
arrival count.  Dominated convergence proves continuity, which is uniform
on the compact parameter set.  Rounding every opening time upward to the
time grid preserves its order.  Thus the dual objective converges uniformly
in \(x\) to \(\Phi_\varepsilon(x)\): Lemma~\ref{lem:tt-bonus-order} shows that the dynamic program has an
optimal ordered rule for every \(x\).

An optimal limiting mixture also exists.  A mixture of the vectors above,
which have \(J+1\) coordinates, needs at most \(J+2\) rules: if more weights
are positive, their vectors augmented by a leading one are linearly
dependent; adjust the weights along this dependence until one vanishes,
without changing their sum or any coordinate, and repeat.  Apply this to
optimal primal mixtures, then take a convergent subsequence of their
weights and opening times.  Continuity preserves all layer constraints.
Consequently the limiting primal value is
\(\min_x\Phi_\varepsilon(x)\), and a mixture attains it.
This argument uses only finite LP duality and compactness.

Since each coefficient \(g_j\) lies in \([0,1]\),
\(\Phi_\varepsilon\) is Lipschitz in \(x\) on the simplex.
Compactness therefore also gives an attained dual minimum.
\end{proof}

\begin{proof}[Proof of Lemma~\ref{lem:tt-class-common}]
Choose \(0<\varepsilon\le\delta/(1+\lambda)\) and fix a minimizer \(x^*\) of \(\Phi_\varepsilon\).
Every rule earns at most \(\Phi_\varepsilon(x^*)\) on this input, while the
mixture in Lemma~\ref{lem:tt-lp-limit} guarantees at least this value on
each layer, hence also on their \(x^*\)-weighted average.
Equality follows: every positively weighted rule is optimal for \(x^*\).
By Lemma~\ref{lem:tt-bonus-order}, all these rules have the same coefficients
as \(\pi_{x^*}\).  Replacing the mixture by this one ordered rule therefore
preserves \emph{all} layer guarantees, including layers with \(x_j^*=0\):
the common arrival law does not depend on the value weights.
Since the weighted average equals the common lower bound,
\[
 g_j^\varepsilon(\pi_{x^*})\ge\Phi_\varepsilon(x^*),\qquad
 x_j^*>0\ \Longrightarrow\
 g_j^\varepsilon(\pi_{x^*})=\Phi_\varepsilon(x^*).
\]
Subtracting the common bonus gives, for every \(j\),
\begin{equation}
 \begin{aligned}
 g_j(\pi_{x^*})&\ge x^*\cdot g(\pi_{x^*})\\
 &=\Phi_\varepsilon(x^*)-\varepsilon\E_{\pi_{x^*}}N_{\rm obs}
 \ge \inf_x\sup_\pi\ALG(\pi;x)-\varepsilon(\lambda+1).
 \end{aligned}
 \label{eq:tt-bonus-layers}
\end{equation}
The last inequality holds because \(x^*\) is a normalized auxiliary input
and the bonus is nonnegative. Our choice of \(\varepsilon\) gives the
claimed single rule. Rounding its opening times up to the time grid
preserves order and, by the continuity argument above, each of its finitely
many layer coefficients converges to the original one. The primal can
choose this rounded rule alone, so
\(\liminf_m\gamma_m\ge\inf_x\sup_\pi\ALG(\pi;x)-\delta\).
The reverse bound holds for every \(m\) by the dual, since grid rules
are legal online rules. Let \(\delta\downarrow0\).

\end{proof}

\begin{proof}[Proof of Lemma~\ref{lem:tt-extension}]
\emph{Idea.} Replacing values by their block means costs at most a
factor \(e^{-\Delta}\).  Delaying acceptance by a one-sided average makes the
curves continuous, and the delayed candidates carry at most a \(2s/c\)
fraction of the prophet reward.

\textbf{Block means.}
For an integrable nondecreasing \(v\), replace its value in each class by
its conditional mean under \(dq/q\).  The given class-based rule
has exactly the same expected reward before and after this replacement:
it never reads the within-class mark.
Since the prophet weights \(dq/q\) by \(q\), whose within-class variation
is at most \(e^\Delta\), its block-mean benchmark satisfies
\[
 e^{-\Delta}\OPT\le\OPT_{\rm blk}\le\OPT.
\]
The upper inequality also follows by conditioning on all class labels and
applying convexity of the maximum to their conditional means.
Consequently the step rule guarantees
\(e^{-\Delta}\min_jg_j(\pi)\) on every profile, including unbounded
integrable ones.

\textbf{One-sided smoothing.}
The resulting ordinary opening curves \(\widehat T_i\) are finite step
functions.  Extend them by one on \(q\le c\), set their values at \(1\)
to their left limits, and for \(0<s\le1/2\) define
\begin{equation}
 T_i^s(q)=\frac1s\int_0^s
        \widehat T_i\!\left(\frac{q-u}{1-u}\right)du.
 \label{eq:tt-smoothing}
\end{equation}
A unit downward jump at \(r<1\) becomes the continuous decrease
\(\min\{1,(q-r)_+/[s(1-r)]\}\).
The curves remain ordered and nonincreasing, are continuous on \([c,1]\),
and equal one at \(c\).  They only delay ordinary acceptance; keep \(\widetilde T_*\)
unchanged.  Before the old policy stops the new one cannot stop earlier.
Any loss can thus be charged to an old ordinary selection whose own new
test rejects it.
For a jump at \(r\), put \(r_u=r+u(1-r)\).  Monotonicity gives
\[
 \int_r^{r_u}v(q)dq
 \le\frac{u}{1-u}\int_{r_u}^1v(q)dq
 \le\frac{u\OPT}{1-u}.
\]
The jumps of each curve have total size at most one.  Sum over both curves,
average over \(u\), and bound the candidate intensity \(dq/q\) by \(dq/c\):
\[
 \begin{aligned}
 \ALG_{\rm step}-\ALG_{\rm smooth}
 &\le\sum_{i=0}^1\int_c^1v(q)
       \bigl(T_i^s(q)-\widehat T_i(q)\bigr)\frac{dq}{q}\\
 &\le\frac{2\OPT}{cs}\int_0^s\frac{u}{1-u}du
 \le\frac{2s}{c}\OPT.
 \end{aligned}
\]
The first bound sums all candidates in the delayed time windows, dropping
the requirement that the old rule reaches them.  Their expected sum is the
intensity integral.  Nonnegative integration also covers unbounded values.
\end{proof}

\paragraph{Coefficient conditions for a common pair of curves.}
Fix a rule \(\pi\) with opening curves. Let \(b\) be the probability of selecting
any item and \(C(q)\) the probability of selecting an ordinary item with
mark above \(q\). Such an item is available with probability \(1-q\), so
\(C(q)/(1-q)\) is the conditional probability of capturing this layer for
\(c\le q<1\). In particular, evaluating this function at the lower boundary of class \(j\)
gives \(g_j(\pi)=C(\widetilde q_{j-1})/(1-\widetilde q_{j-1})\) for
\(1\le j\le J\), and \(g_0(\pi)=b\).
Let \(r(q)\) be the probability of accepting a separately
inserted ordinary candidate of mark \(q\) and independent uniform time, and
\(r_*\) the probability of selecting the special item.  Then
\begin{equation}
 b=r_*+\int_c^1r(q)\frac{dq}{q},\qquad
 C(q)=\int_q^1r(s)\frac{ds}{s},\qquad
 \ALG=ar_*+\int_c^1v(q)r(q)\frac{dq}{q}.
 \label{eq:tt-cont-coeff}
\end{equation}
These identities use the same insertion argument as
Section~\ref{app:tt-transfer}.
Decompose \(v\) into its baseline \(a\) and nonnegative increments above
each cutoff.  Their prophet coefficients are \(1\) and \(1-q\), whereas
the online coefficients are \(b\) and \(C(q)\).  Thus
\begin{equation}
 \ALG\ge\gamma\OPT\text{ for all profiles}
 \quad\Longleftrightarrow\quad
 b\ge\gamma,\qquad C(q)\ge\gamma(1-q)\quad(c\le q<1).
 \label{eq:tt-cont-certificate}
\end{equation}
Necessity uses a single layer; sufficiency uses nonnegative integration and
monotone truncation.  These cumulative conditions suffice without the stronger
pointwise calibration used in Lemma~\ref{lem:ordinary-calibration}.

\subsection{Finite-input comparison and proof of asymptotic optimality}
\label{app:tt-transfer}

For the algorithmic lower bound we compare the same opening curves in both
models. For the converse bound we simulate a finite-input policy in the
auxiliary model. Together these comparisons give the following uniform
bound on the difference between the optimal ratios.

\begin{lemma}[Finite-size error at bounded intensity]
\label{lem:tt-uniform-rate}
For every \(B>0\) and \(n\ge1\),
\begin{equation}
 \sup_{0<\lambda\le B}|\Gamma_n(e^{-\lambda})-G(\lambda)|
 \le\frac{10(1+B)^2}{n}.
 \label{eq:tt-uniform-rate}
\end{equation}
\end{lemma}

Hold \(\lambda,c,a,v\) fixed, and couple the canonical finite input with its
auxiliary counterpart.  Their common benchmark is \eqref{eq:tt-common-opt}.
The auxiliary expected total ordinary value satisfies
\begin{equation}
 M:=\int_c^1v(q)\frac{dq}{q}\le(1+\lambda)\OPT.
 \label{eq:tt-total-value}
\end{equation}
Indeed, the baseline layer has ratio \(\lambda\), and a layer starting at \(x\ge c\)
has ratio \((-\log x)/(1-x)\le \lambda/(1-c)\le1+\lambda\).

\paragraph{Transferring a fixed rule to finite inputs.}
Freeze any deterministic acceptance rule depending only on time, mark, and
special state, and rejecting ordinary marks at most \(c\).  This includes
both the optimal rule of the auxiliary dynamic program and the common continuous curves.
Fix a candidate and the special time.  If the candidate's own test rejects it,
or an earlier special arrival would be accepted, its contribution is zero
in both models.  Otherwise acceptance requires no earlier ordinary item in
a specified acceptance region.  Let \(\ell(q)\in[0,1]\) be the region's time
length at mark \(q\).  Write \(\regct\) for its expected auxiliary point count
and \(p_n\) for one finite item's probability of falling in it:
\[
 \regct=\int_c^1\ell(q)\frac{dq}{q}\le \lambda,\qquad
 p_n=\frac1n\int_c^1\ell(q)q^{1/n}\frac{dq}{q}.
\]
If the special item was rejected earlier, the region consists of disjoint
state-one and state-zero time intervals, so still \(\ell\le1\).
The auxiliary void probability is \(e^{-\regct}\).  There are \(n-1\) other
finite items for an ordinary candidate, and \(n\) for the special candidate.
Let \(\ell_*\) indicate \([e^{-\regct},1]\).  It has the same
\(dq/q\)-integral as \(\ell\), and
\((\ell-\ell_*)(q^{1/n}-e^{-\regct/n})\le0\).
Integration gives \(p_n\le1-e^{-\regct/n}\), hence
\begin{equation}
 (1-p_n)^{n-1}\ge(1-p_n)^n\ge e^{-\regct}.
 \label{eq:tt-void}
\end{equation}
The ordinary candidate densities differ by the factor
\(q^{1/n}\in[e^{-\lambda/n},1]\); special times have the same law.
For ordinary Poisson candidates, conditioning on the point count and using
\(k e^{-\lambda}\lambda^k/k!=\lambda e^{-\lambda}\lambda^{k-1}/(k-1)!\) replaces the sum over
candidates by one inserted candidate against an independent background.
Multiplying \eqref{eq:tt-void} by nonnegative candidate values and integrating
gives \eqref{eq:tt-fixed-transfer} for this same rule.
Nonnegative integration covers unbounded integrable inputs.
This transfers a fixed rule.  To bound finite optimal rewards in the other
direction, we must also allow policies that use the remaining item count.

\begin{lemma}[Online simulation of finite policies]
\label{lem:tt-simulation}
Fix \(\lambda>0\) and an auxiliary profile \((a,v)\) at \(c=e^{-\lambda}\).
Let \(\operatorname{ONL}_n\) and \(\operatorname{ONL}_{\rm P}\) be the
optimal online rewards of the canonical finite input and of the auxiliary
input, respectively.  Then
\[
 \operatorname{ONL}_n-\operatorname{ONL}_{\rm P}
 \le\frac{2(1+\lambda)^2\OPT}{n}.
\]
\end{lemma}
\begin{proof}
\emph{Idea.} The maximum in each ordinary bin has the finite-item law.
We use the first value in the bin to simulate what a finite policy sees.
We then account for the special bin and the extra points used to generate
the bins.

Temporarily increase the ordinary intensity by \((n+1)/n\) and divide time
into \(n+1\) equal bins.  The special bin \(\binix_*\) is uniform and independent
of the ordinary points; each bin has mark intensity \(dq/(nq)\).
In bin \(i\), let \(X_i^{\mathrm{first}}\) be the value of the first
ordinary arrival and \(X_i^{\max}\) the largest ordinary value. Both are
zero in an empty bin. The probability of no mark above \(q\in[c,1]\) is
\(q^{1/n}\), so \(X_i^{\max}\) has the canonical finite-item law.
After deleting the special bin, the \(n\) remaining pairs, in arrival
order, are iid and independent of the special position.

In each remaining bin, draw the simulated value \(X_i'\) from
\(\mathcal L(X_i^{\max}\mid X_i^{\mathrm{first}})\)
using fresh randomness independently across bins. Pass \(X_i'\) to an
optimal finite-input policy. If it accepts, collect \(X_i^{\mathrm{first}}\). Handle the
special item as in the finite policy, and let \(R\) be the reward of this
ideal simulation. Since \((X_i^{\mathrm{first}},X_i')\) has the same law as
\((X_i^{\mathrm{first}},X_i^{\max})\), the finite policy sees its usual
input and \(X_i'\ge X_i^{\mathrm{first}}\) almost surely. The loss on each
path is at most \(\sum_{i\ne\binix_*}(X_i'-X_i^{\mathrm{first}})\).
Taking expectations gives
\[
 \E R\ge\operatorname{ONL}_n-n\E(X_1^{\max}-X_1^{\mathrm{first}}).
\]
The expected total value in one bin is \(M/n\), and its expected first
value is \((1-e^{-\lambda/n})M/\lambda\).  A maximum is at most the sum, so
\begin{equation}
 n\E(X_1^{\max}-X_1^{\mathrm{first}})\le M\left(1-\frac{1-e^{-\lambda/n}}{\lambda/n}\right)
       \le\frac{\lambda M}{2n}.
 \label{eq:tt-bin-loss}
\end{equation}
The last step uses
\(1-(1-e^{-x})/x=\int_0^1(1-e^{-xt})dt\le x/2\).

We now simulate the policy online in the enhanced process. Without knowing
the special bin in advance, we can reproduce the ideal simulation whenever
that bin contains no ordinary point.
At the first ordinary arrival in bin \(i\), immediately draw \(X_i'\) as above
and feed it to the finite policy. If it accepts, collect \(X_i^{\mathrm{first}}\).
Ignore later ordinary arrivals in that bin.
At the end of a bin containing neither an ordinary point nor the special
item, feed a virtual zero.  Feed a special arrival immediately and ignore
subsequent ordinary points in that bin.  If an ordinary point has already
been fed from the special bin, abort an unstopped simulation when the special
item arrives.  Also abort before feeding a would-be \((n+1)\)-st virtual
ordinary item.  A virtual zero also undergoes the conditional sampling step
with \(X_i^{\mathrm{first}}=0\); if the policy accepts the resulting virtual value, terminate
with zero reward.
These rules are online and have nonnegative rewards on every path.

For analysis only, define \(R\) on the enhanced sample using the same
policy coins, the first values of all bins except \(\binix_*\), and the special
item in position \(\binix_*\).  This preserves the reward law analyzed above;
the policy does not read within-bin times.  Let \(E\) be the event that bin \(\binix_*\) has no ordinary
point.  Conditional on \(\binix_*\), it is independent of the other bins and
policy coins and has probability \(e^{-\lambda/n}\), independent of \(\binix_*\).
The online and ideal simulations agree on \(E\), so the enhanced simulation
has expected reward at least
\(\E[\mathbf1_E R]=e^{-\lambda/n}\E R\).

Finally, the original auxiliary process can run the enhanced simulation by
adding independent virtual points of intensity \(dt\,dq/(nq)\).
If a virtual point is selected, terminate with zero; otherwise keep the
actual selection.  The loss is at most the total virtual value, of expectation
\(M/n\).  Combining the three comparisons gives
\[
 \operatorname{ONL}_{\rm P}
 \ge e^{-\lambda/n}\E R-\frac Mn
 \ge e^{-\lambda/n}\left(\operatorname{ONL}_n-\frac{\lambda M}{2n}\right)
       -\frac Mn.
\]
Using \(1-e^{-\lambda/n}\le\lambda/n\), \(\operatorname{ONL}_n\le\OPT\),
and \eqref{eq:tt-total-value}, we conclude
\[
 \operatorname{ONL}_n-\operatorname{ONL}_{\rm P}
 \le\frac{\lambda\OPT+(1+\lambda/2)M}{n}
 \le\frac{2(1+\lambda)^2\OPT}{n}.
\]
\end{proof}

\begin{proof}[Proof of Lemma~\ref{lem:tt-uniform-rate} and the fixed-parameter comparisons in Lemma~\ref{lem:tt-transfer}]
The comparison for one fixed rule proves \eqref{eq:tt-fixed-transfer},
and Lemma~\ref{lem:tt-simulation} bounds
\(\operatorname{ONL}_n-\operatorname{ONL}_{\rm P}\) from above.
For the reverse bound, apply \eqref{eq:tt-fixed-transfer} to the auxiliary
optimal rule from the dynamic program: its loss is at most \(\lambda\OPT/n\).
Both bounds are uniform over all profiles, including marked ties and
unbounded values.  Taking infima and using the separation argument of
Section~\ref{app:tt-poisson} proves \eqref{eq:tt-uniform-rate} and the claimed convergence at fixed \(\lambda\).
\end{proof}

\paragraph{Discarding low ranks to bound the finite-size error.}\label{app:tt-quantitative}

For the common curves of Lemma~\ref{lem:tt-direct-common},
\eqref{eq:tt-fixed-transfer} gives, uniformly over profiles and all \(n\ge1\),
\begin{equation}
 \frac{\ALG_n}{\OPT}\ge e^{-\lambda/n}(G(\lambda)-\eta)
                    \ge e^{-\lambda/n}(\Gopt-\eta).
 \label{eq:tt-all-targets}
\end{equation}

\begin{lemma}[Prophet reward after discarding low ranks]
\label{lem:tt-truncation}
Let \(B>0\) and let \((F,a)\) be a legal input with \(c=F(a)^n\).  Replace
by zero every ordinary value at most \(a\) and, if \(c<e^{-B}\), also every
ordinary value with \(U^n\le e^{-B}\).  The resulting input has parameter
\(c'=\max\{c,e^{-B}\}\), so \(-\log c'\le B\), and its prophet reward
\(\OPT_{\rm keep}\) satisfies
\[
 (1-e^{-B})\OPT\le\OPT_{\rm keep}\le\OPT.
\]
\end{lemma}
\begin{proof}
The maximum \(q\) is uniform and its prophet value is a nondecreasing function
of \(q\).  Its upper-tail integral is at least \(1-e^{-B}\) times its full
integral; keeping the special item can only increase this bound.
\end{proof}

Given any original input and \(B>0\), apply
Lemma~\ref{lem:tt-truncation}.
Apply \eqref{eq:tt-all-targets} at \(c'\), and extend the ordinary curves
by one on \([c,c']\).  Continuity is preserved because the constructed
curves equal one at \(c'\).  If \(\Gopt-\eta\ge0\), the preceding
inequality and \(0\le\Gopt\le1\) give
\[
 \ALG_n/\OPT\ge\Gopt-e^{-B}-B/n-\eta.
\]
If \(\Gopt-\eta<0\), the same conclusion follows from nonnegative
reward.  The case \(c=0\) is included in the truncation, and at \(c=1\) one
waits for the special item. The chosen curves depend only on \(B,\eta,c\),
which proves the uniform lower bound in Lemma~\ref{lem:tt-transfer}.

The same truncation works on the input side.  For \(\lambda>B\), it gives
\[
 \Gamma_n(e^{-\lambda})\ge(1-e^{-B})\Gamma_n(e^{-B}),\qquad
 G(\lambda)\ge(1-e^{-B})G(B).
\]
In the auxiliary model, retaining marks above \(e^{-B}\) gives exactly the
intensity-\(B\) model, so the policy for the retained input can skip
discarded points. In the finite model, feed each discarded item to that
policy as a zero at its original position and advance its item count.
Use the randomized rank in \eqref{eq:tt-quantile} if the cutoff splits an
atom. The simulated input then has the truncated law, and any selected
item has actual value at least its simulated value.  The retained input's optimal ratio is at least the
corresponding worst-input infimum.  Let any policy approximation error
tend to zero, then take infima over the original inputs.
Including the endpoint classes as above, truncation gives
\[
 0\le\inf_{0<\lambda\le B}\Gamma_n(e^{-\lambda})-\Gamma_n\le e^{-B},\qquad
 0\le\inf_{0<\lambda\le B}G(\lambda)-\Gopt\le e^{-B}.
\]
By \eqref{eq:tt-uniform-rate}, the two restricted infima differ by at most
\(10(1+B)^2/n\).  Their truncation errors lie in the same interval,
so their difference contributes at most \(e^{-B}\).
Consequently
\begin{equation}
 |\Gamma_n-\Gopt|\le e^{-B}+10(1+B)^2/n
 \le\frac{1+10(1+\log n)^2}{n}
 \qquad(B=\log n,\ n\ge2).
 \label{eq:tt-global-rate}
\end{equation}
\begin{proof}[Completion of the proof of Theorem~\ref{thm:tt-main}]
Taking \(B=\log n\) and \(\eta=1/n\) in the uniform guarantee of
Lemma~\ref{lem:tt-transfer} gives
\(\ALG_n/\OPT_n\ge\Gopt-(\log n+2)/n\) for all legal inputs with
\(n\ge2\), using the same curves at each \(n,c\).
Equation~\eqref{eq:tt-global-rate} gives \(\Gamma_n\to\Gopt\).

\textbf{Hard inputs against every algorithm.}
By the definition of an infimum, choose for each \(n\) a legal input with
ratio between \(\Gamma_n\) and \(\Gamma_n+1/n\).  If its special value is zero,
increase it by \(\OPT_n/n^2\).  The optimum and prophet change by at most
this amount; using \(\operatorname{ONL}_n\le\OPT_n\), their ratio changes
by at most \(1/n^2\).  Scale the resulting positive special value to one,
and denote the ordinary distribution by \(F_n\).  Then
\[
 \Gamma_n\le\frac{\operatorname{ONL}_n(F_n,1)}{\OPT_n(F_n,1)}
       \le \Gamma_n+1/n+1/n^2.
\]
Together with \eqref{eq:tt-global-rate}, this proves
\eqref{eq:tt-main-upper} and Theorem~\ref{thm:tt-main}.
The optimal online reward bounds the reward of every online algorithm on
these inputs.
\end{proof}

\subsection{Numerical evaluation of the common constant}
\label{app:tt-numerical}

We evaluate the constant in \eqref{eq:tt-gamma-variational}. For the lower
bound we construct ordinary opening curves for which every value layer has
a surplus proportional to the same scalar. The only delicate range of
parameters then requires a curvature bound and one accurate evaluation.
For the upper bound we fix a single input and bound its optimal online
reward using the residual of the dynamic program. Together the bounds give
\(0.722635375\le\Gopt\le0.722635384393573\).\footnote{\raggedright The
verification commands are \texttt{python3 -B verify.py lower} and
\texttt{python3 -B verify.py upper} in the
\href{https://github.com/JiaSalixYe/prophet-secretary-one-special-item-certificates/tree/42449da1f143e47f0b0c40112f5024fdbe01aac8}{certificate repository}
(revision \texttt{42449da}).}

\paragraph{Reducing all value layers to one probability.}
Fix \(g=0.722635375\). Use the absolute rank coordinate \(x=-\log q\),
so ordinary points have intensity \(dt\,dx\) on \([0,1]\times[0,\lambda]\).
In this section write \(t_i(x)=T_i(e^{-x})\), \(u=\widetilde T_*\), and
\(R(x)=r(e^{-x})\). Recall that \(b\) is the probability of selecting
any item and \(r_*\) is the probability of selecting the special item.

\begin{lemma}[Certificates for a fixed parameter]
\label{lem:tt-auxiliary-certificate}
At a fixed \(\lambda>0\), a rule satisfying \eqref{eq:tt-cont-certificate}
at ratio \(g\) gives \(G(\lambda)\ge g\). Each admissible input gives an
upper bound on \(G(\lambda)\) through its optimal online ratio. In
particular, \(G(\lambda)\le\Phi_\varepsilon(x)\) for each normalized
class profile \(x\) and observation bonus \(\varepsilon>0\).
\end{lemma}
\begin{proof}
The lower bound holds for every value profile. For the upper bound take
the infimum in \eqref{eq:tt-G}; adding the observation bonus can only
increase the online reward.
\end{proof}

\begin{lemma}[Equalizing the value layers]
If \(R\) is absolutely continuous, \(R'(x)=-g e^{-x}\) almost everywhere,
and \(r_*=g e^{-\lambda}\), then
\[
 C(e^{-x})-g(1-e^{-x})=\frac{x}{\lambda}(b-g)
 \qquad(0\le x\le\lambda).
\]
Consequently \(b\ge g\) suffices for all value profiles.
\end{lemma}
\begin{proof}
The derivative condition makes \(R(x)-g e^{-x}\) constant.
By \eqref{eq:tt-cont-coeff}, its integral over \([0,\lambda]\) is
\(b-r_*-g(1-e^{-\lambda})=b-g\). Integrating over \([0,x]\) gives the
identity, and \eqref{eq:tt-cont-certificate} gives the guarantee.
\end{proof}

\paragraph{Constructing the curves on the central interval.}
Set \(h=5/16\), \(k=3/7\), and \(B=723/1280\). For
\(h\le\lambda\le B\), take \(t_0(x)=k(x-h)_+\): after rejecting the
special item, the best ranks open immediately. We determine \(t_1\) by
the derivative condition of the lemma. Let \(S_i(s)\) be the probability
that the rule is still running in state \(i\) at time \(s\), where state
1 means the special item is unseen and state 0 means it was rejected.
Conditioning on the time of an inserted candidate gives
\[
 R(x)=\int_{t_1(x)}^1S_1(s)\,ds+\int_{t_0(x)}^1S_0(s)\,ds .
\]
Thus the two openings must satisfy
\begin{equation}
 S_1(t_1(x))t_1'(x)+S_0(t_0(x))t_0'(x)=g e^{-x}.
 \label{eq:tt-balanced-openings}
\end{equation}
The flat part of \(t_0\) lets us solve this equation in two stages.

For \(x\le h\), write \(q(s)=\exp(-t_1^{-1}(s))\), and let \(H(s)\)
be the cumulative ordinary intensity eligible in state 1 by time \(s\).
Then \(S_1(s)=(1-s)e^{-H(s)}\). Starting at \((q,H)=(1,0)\), solve
\[
 q'=-(1-s)e^{-H}/g,\qquad H'=-\log q
\]
until \(q=e^{-h}\). This determines \(t_1\) up to rank \(h\). On this
early time interval also solve \(P'=e^{-H}-(h+s/k)P\), \(P(0)=0\).
For \(s\le t_0(\lambda)\) this is the state-0 probability: a rejected
special item enters that state at rate \(e^{-H}\), and eligible ordinary
points leave it at rate \(h+s/k\), provided \(s<u\).

For \(x\ge h\), put \(t=t_1(x)\) and \(A=H(t)\). Continue from
\((t_1(h),H(t_1(h)))\) by solving
\[
 t'=\frac{e^A}{1-t}\bigl(g e^{-x}-kP(k(x-h))\bigr),\qquad A'=xt'.
\]
These equations use only previously computed values of \(P\):
\(t_1(h)\ge g(1-e^{-h})>k(B-h)\). They define increasing openings
through \(B\). Indeed \(0\le P(s)\le s\) and
\(g(1-B)>k^2(B-h)\) give \(t'>0\). Until \(t=1/2\) we have
\(A\le xt\le x/2\), hence \(t-t^2/2\le2g(1-e^{-B/2})<3/8\).
This bound applies to both stages and keeps \(t<1/2\) and \(t'\le2g\).
For each \(\lambda\) use the restrictions of these same curves to
\([0,\lambda]\). With \(T=t_1(\lambda)\) and
\(M=\int_0^\lambda t_1(x)\,dx\), take
\[
 u=1-\lambda^{-1}\log(1+g\lambda e^{-M}).
\]
The interval bounds below verify \(u>T\ge t_0(\lambda)\), as required
in the construction. Thus
\(r_*=\int_u^1 e^{-\lambda s+M}ds=g e^{-\lambda}\), and
\eqref{eq:tt-balanced-openings} gives the other hypothesis of the lemma.

\paragraph{Certifying the minimum of \(b\).}
Here \(b=b(\lambda)\) denotes the selection probability of the rule just
constructed. The following two estimates suffice:
\[
 b''(\lambda)>9/2000\quad(h<\lambda<B),\qquad
 b(\lambda_0)-g>3.609\cdot10^{-9},\quad
 |b'(\lambda_0)|<1.045\cdot10^{-7},\quad \lambda_0=0.40714 .
\]
Indeed, minimizing the quadratic lower bound at \(\lambda_0\) shows that
\(b(\lambda)\ge b(\lambda_0)-b'(\lambda_0)^2/(2\cdot9/2000)>g\)
throughout the interval.

To obtain these estimates, set \(H_i(s)=\int_0^\lambda(s-t_i(x))_+dx\).
The rule selects nothing precisely when the special arrival at \(s<u\)
is rejected and no ordinary point is eligible before or after it. Thus
\[
 1-b=\int_0^u Q(s)ds,\qquad
 Q(s)=e^{-H_1(s)-H_0(1)+H_0(s)} .
\]
Write \(F_1=e^{-\lambda+M}\), \(s_0=t_0(\lambda)\), and
\(w(s)=1-\max(s,s_0)+(s-T)_+\). Since the ordinary curves are fixed
in absolute rank, \(\partial_\lambda Q=-wQ\). Also \(Q\le F_1\) because
\(t_0\le t_1\), with equality for \(s\ge T\). Differentiating twice gives
\[
 \frac{b''}{F_1}\ge -u''+2(1-T)u'
 -\left[s_0((1-s_0)^2+k)+\int_{s_0}^{T}(1-s)^2ds
                  +(u-T)((1-T)^2+T')\right].
\]
Indeed, the integrated term in \((1-b)''\) is
\((w^2-\partial_\lambda w)Q\), where \(-\partial_\lambda w\) is
\(k,0,T'\) on the three successive intervals. The moving internal
endpoints cancel by continuity.

All numerical bounds use outward-rounded intervals. For the curvature
bound use rank steps \(X=[x,x+\Delta]\) of width
\(\Delta=\min\{1/1024,B-x\}\), so \(h\) is a grid point. On each step, enclose
\(t,A,M\) throughout the step using \(0<t'\le2g\), \(A'=xt'\) and
\(M'=t\). Evaluate the right side for \(t'\) on this box to get an
interval \(D\), omitting the \(kP\) term before \(h\). After \(h\) use
\(s e^{-(B+h+s/k)s}\le P(s)\le s\), by the integrating factor.
Write \(t(X)\) for the enclosure of \(t\) on \(X\) and \(XD\) for the
interval product of \(X\) and \(D\).
Add \(\Delta(D,XD,t(X))\) to the left-endpoint enclosure of \((t,A,M)\).
Evaluate \(1-u=\int_0^1(e^M/g+\lambda z)^{-1}dz\) and its first two
derivatives by interval bounds on segments of width \(1/128\).
This verifies \(u>T\) and gives \(b''/F_1>0.009\);
\(F_1\ge e^{-B}>1/2\).
At \(\lambda_0\) integrate \(Q\) and \(wQ\) separately on the three
intervals cut by \(s_0,T\), using
\(b'=\int_0^u wQ\,ds-F_1u'\).
For reproducibility, on \([0,T]\) put \(V=e^{\lambda s-H_1(s)}\).
Then \(Q=e^{-\lambda}V\exp((s-s_0)^2/(2k))\) up to \(s_0\),
and \(Q=e^{-\lambda}V\) from \(s_0\) to \(T\).
Integrate the early correction in time on \([0,s_0]\) and the integrals
of \(V\) and \((1-s)V\) up to \(T\) in rank on \([0,h]\) and
\([h,\lambda_0]\), using \(ds=t_1'(x)dx\). Use 256 equal steps on
each of these three ranges. On each step enclose the solution by a box
whose initial padding exceeds the step length times the supremum of
the absolute derivative in that box. Taylor expansion through degree
three, with the fourth derivative enclosed on that box, gives the stated
bounds on the value and slope.

\paragraph{The remaining parameters.}
For \(0<\lambda\le1/10\), accept every ordinary point and open the
special item at \(u=4/15+\lambda/3\). Then \(b=1-ue^{-\lambda}\) and
\(R(x)=\int_0^1e^{-\lambda s}(1-(s-u)_+)ds\). The linear lower and
quadratic upper Taylor bounds for \(e^{-y}\) give
\(b\ge1457/2000\) and \(R(x)\ge43427/60000\), both above \(g\).

On \([1/10,h]\cup[B,3]\), use the ordinary opening curve
\eqref{eq:ordinary-threshold} with target \(g\) in both states. In
absolute rank it is
\[
 t(x)=\int_0^x\frac{dy}{1+y+((1-g)/g)e^y},\qquad
 p(x)=1-g+g(1+x)e^{-x}.
\]
The probability of no eligible ordinary arrival by \(t(x)\) is \(p(x)\):
both have initial value one and derivative \(-xp(x)t'(x)\).
Put \(T=t(\lambda)\), \(f=p(\lambda)e^{-\lambda(1-T)}\) and
\(u=\min(1,(1-g)/f)\). Then \(b=1-uf\ge g\).
When \(T\le u\), differentiating the inserted candidate's acceptance
probability gives \(R'(x)=-p(x)t'(x)=-g e^{-x}\). It suffices to check
\(R(\lambda)\ge g e^{-\lambda}\), where
\[
 R(\lambda)=\int_0^{1-T}p(\lambda)e^{-\lambda s}
                  [1-(T+s-u)_+]ds .
\]
Both scalar inequalities hold throughout the stated ranges. To verify
them on a parameter interval \([a,b_1]\), use upper bound \(T^+\) for
\(t(b_1)\) and lower bound
\(u^-=\min(1,(1-g)/(p(a)e^{-a(1-T^+)}))\).
Since \(t\) increases and \(p\) decreases, replacing
\((T,u,\lambda)\) by \((T^+,u^-,b_1)\) lowers the last integral.
Bisect until \(T^+\le u^-\) and the integral exceeds \(g e^{-a}\).
Midpoint and trapezoid sums of mesh at most \(1/128\) enclose \(t\):
its integrand is convex on \([0,3]\), since its second derivative has
numerator \(2+(3-x)y+y^2\) and positive denominator, with
\(y=((1-g)/g)e^x\).

Finally, for \(\lambda\ge3\) ignore the special item and all ranks
\(x>3\). Use the same ordinary curve with target \(g'=29/40\) on
\([0,3]\). The retained process has intensity three. The same trapezoid
bound gives \(t(3)<1717/2000\) and
\(p(3)/(1-g')<1.528< e^{3(1-1717/2000)}\), so
\(f=p(3)e^{-3(1-t(3))}\le1-g'\).
Hence \(b=1-f\ge g'\) and \(R(3)=(p(3)-f)/3\ge g'e^{-3}\).
The derivative identity gives \(R(x)\ge g'e^{-x}\) for \(0\le x<3\).
Integrating gives \(C(e^{-x})\ge g'(1-e^{-x})\) for \(0\le x\le3\).
For \(3\le x\le\lambda\), \(C(e^{-x})=b\).
Thus \(G(\lambda)\ge g\) in all ranges.

\paragraph{Bounding the optimal reward on the hard input.}
For the upper certificate take \(a=1\) and the 513-class step profile at
\(\lambda=5089302977114013/12500000000000000\).  Let \(\widehat V_0,\widehat W\) be the continuation rewards
of a fixed rule, with the same normalization as \eqref{eq:tt-dp}.
Let \(\delta_0,\delta_1\ge0\) be the residuals obtained by substituting
these rewards into the two right sides of \eqref{eq:tt-dp} and subtracting
\(\widehat V_0',\widehat W'\), respectively.  They are nonnegative because
the right sides maximize over the current acceptance decision.  Comparing
with the optimal solutions gives
\[
 V_0(\tau)-\widehat V_0(\tau)\le\int_0^\tau\delta_0(u)du,
 \qquad
 W(1)\le\widehat W(1)+
 \int_0^1\bigl((1-\tau)\delta_0(\tau)+\delta_1(\tau)\bigr)d\tau.
\]
Indeed, the ordinary positive-part terms decrease with continuation reward,
and \(\max\{1,x\}\) is 1-Lipschitz.  The two differential inequalities
follow in order; integration gives the displayed bounds.  Dividing the
second upper bound by a positive lower enclosure of \eqref{eq:tt-common-opt}
gives the desired upper bound on \(\Gopt\).

For the step profile, split remaining time at every decision switch.  On a resulting
interval \([\tau_-,\tau_+]\), let \(\ell_i\) be the accepted ordinary intensity and
\(B_i\) its value-weighted intensity in state \(i\); let
\(\beta\in\{0,1\}\) indicate rejection of the special item.  Then
\[
 \widehat V_0'=B_0-\ell_0\widehat V_0,\qquad
 \widehat W'=1-\beta+\beta\widehat V_0+\tau B_1-\ell_1\widehat W.
\]
These equations have explicit solutions in exponentials.  To bound the
decision losses by endpoint values, it suffices to verify that both
continuation rewards are nondecreasing.  Write
\(\widehat V_1=\widehat W/\tau\) and
\[
 U=\max\{\widehat V_1(\tau_-),\max(1,\widehat V_0(\tau_+))+\tau_+ B_1\}.
\]
For the chosen rule, we verify \(\widehat V_0'\ge0\), \(B_1-\ell_1U\ge0\), and
\(\widehat V_1'(\tau_-)\ge0\).  The equation for \(\widehat V_1\) points
inward at \(U\), so \(\widehat V_1\le U\); moreover,
\[
 \tau\widehat V_1''=
 \beta\widehat V_0'+B_1-\ell_1\widehat V_1
 -(2+\tau\ell_1)\widehat V_1'.
\]
Thus its derivative cannot cross from nonnegative to negative.  On the first
interval \(\tau_-=0\), the chosen rule accepts the special item, and the limits
are \(\widehat V_1(0+)=1\) and
\(\widehat V_1'(0+)=(B_1-\ell_1)/2\).
Both continuation rewards are therefore nondecreasing on each interval.

To make the residual bound explicit, write \(\rho_j\) and \(v_j\)
for the intensity and value of class \(j\).  On \([\tau_-,\tau_+]\), let \(E_i\)
be the sum of \(\rho_j(\widehat V_i(\tau_+)-v_j)_+\) over classes accepted
in state \(i\), and of \(\rho_j(v_j-\widehat V_i(\tau_-))_+\) over rejected
classes.  Monotonicity gives these upper bounds on every ordinary decision
loss.  The special-item loss is bounded by
\(E_*=(\widehat V_0(\tau_+)-1)_+\) if accepted, and by
\(E_*=(1-\widehat V_0(\tau_-))_+\) if rejected.  Hence, throughout this
interval, \(\delta_0\le E_0\) and \(\delta_1\le E_*+\tau E_1\), so
\[
 \int_{\tau_-}^{\tau_+}\bigl((1-\tau)\delta_0+\delta_1\bigr)d\tau
 \le(\tau_+-\tau_-)\bigl((1-\tau_-)E_0+E_*+\tau_+ E_1\bigr).
\]
Summing these bounds controls the optimal online reward, including the
loss from any inaccurately located decision switch.

Applying the preceding estimates with exact rational arithmetic and
outward-rounded interval bounds gives \(G(\lambda)\ge0.722635375\)
for every \(\lambda>0\), and the fixed input gives
\(\Gopt\le0.722635384393573\).  Both bounds round to \(0.72263538\)
at eight decimal places.  This determines the numerical approximation;
the equality of the asymptotic lower and upper bounds was established
in Theorem~\ref{thm:tt-main}.

\section{\texorpdfstring{Finite-count refinement and a value-free formulation}{Finite-count refinement and a value-free formulation}}
\label{app:refinements}

This appendix is independent of the proof of Theorem~\ref{thm:tt-main}
and of the numerical certificates in Appendix~\ref{app:two-threshold}.
Theorem~\ref{thm:tt-finite} shows that count-based two-threshold policies are
optimal in the worst case for every finite \(n\) and fixed \(c\in(0,1)\), and
Section~\ref{app:tt-value-elimination} gives an equivalent formulation of
\(G(\lambda)\) without value profiles.

\subsection{Finite-count refinement: value layers and a flow LP}
\label{app:tt-flow}

The proof of Theorem~\ref{thm:tt-finite} occupies this and the next two subsections.

State \((k,i)\) means that the algorithm has not stopped, \(k\) ordinary items
remain, and the special item is unseen if \(i=1\), or has been rejected if
\(i=0\).  At an ordinary decision, \(k\) includes the current item.
A count-based two-threshold policy accepts an ordinary item when
\(U>u_{i,k}\), where \(u_{i,k}\in[0,1]\), \(1\le k\le n\), and
\begin{equation}
 u_{0,k}\le u_{1,k},\qquad u_{i,k+1}\ge u_{i,k}.
 \label{eq:tt-order}
\end{equation}
The special item has one count boundary, with randomization allowed only at
that boundary.

\begin{theorem}[Exact finite-count optimality]
\label{thm:tt-finite}
For every \(n\ge1\) and \(c\in(0,1)\), there is a count-based two-threshold
policy depending only on \(n,c\) whose worst ratio over all inputs with
\(F(a)^n=c\) is \(\Gamma_n(c)\).
\end{theorem}

Fix \(n,c\) and a grid \(c=\widetilde q_0<\widetilde q_1<\cdots<\widetilde q_J=1\).  Set
\[
 \clp_0=c^{1/n},\qquad \clp_j=\widetilde q_j^{1/n}-\widetilde q_{j-1}^{1/n}\quad(1\le j\le J).
\]
An ordinary item has class \(j\) with probability \(\clp_j\).  Its value is
zero in class zero and \(\widetilde v_j\) in class \(j\ge1\), where
\(a\le \widetilde v_1\le\cdots\le \widetilde v_J\).
These are quantile classes in increasing value order, not the Bernoulli-atom
labels in Section~\ref{sec:coefficients}.  In particular, \(\widetilde q_j\) is the
probability that the maximum sampled class is at most \(j\), even if two
classes have equal values.

Replacing ordinary values at most \(a\) by zero leaves the prophet unchanged
and cannot increase the optimal online reward.  A lower-bound policy simply
ignores them.  Ties with \(a\) are permitted temporarily.
Write \(\Delta \widetilde v_1=\widetilde v_1-a\) and
\(\Delta \widetilde v_\ell=\widetilde v_\ell-\widetilde v_{\ell-1}\) for \(\ell\ge2\).  Then
\begin{equation}
 \OPT=a+\sum_{\ell=1}^J(1-\widetilde q_{\ell-1})\Delta \widetilde v_\ell.
 \label{eq:tt-layer-opt}
\end{equation}
In the following sums \(j\) runs from 1 to \(J\), excluding class zero.
For a policy rejecting class zero, let \(r_*\) be its probability of selecting the special item,
\(Y_j\) its probability of selecting an ordinary item of class \(j\), and put
\[
 b=r_*+\sum_jY_j,\qquad C_\ell=\sum_{j\ge\ell}Y_j.
\]
The policy reads classes rather than numerical values.  For every ordered
value vector it has reward
\begin{equation}
 \ALG=ab+\sum_{\ell=1}^J\Delta \widetilde v_\ell C_\ell.
 \label{eq:tt-layer-alg}
\end{equation}
Consequently its guarantee is equivalent to the simultaneous layer conditions
\begin{equation}
 \ALG\ge\gamma\OPT\text{ for all }a,\Delta \widetilde v_\ell\ge0
 \quad\Longleftrightarrow\quad
 b\ge\gamma,\qquad C_\ell\ge\gamma(1-\widetilde q_{\ell-1})\ (1\le\ell\le J).
 \label{eq:tt-certificate}
\end{equation}
Sufficiency follows by nonnegative weighting; necessity uses one layer at a time.

\paragraph{Flow constraints and execution.}
Let \(w_k^i\) be the probability of reaching state \((k,i)\) just before the
next item is revealed.  Let \(y_{k,j}^i\) be the unconditional probability of
selecting class \(j\) in that state, and \(z_k\) that of selecting the special
item in state \((k,1)\).  All variables are nonnegative.  We impose
\begin{equation}
 \begin{gathered}
 w_n^1=1,\qquad y_{k,j}^1\le\frac{k}{k+1}\clp_jw_k^1,
 \qquad y_{k,j}^0\le\clp_jw_k^0,\qquad
 z_k\le\frac{w_k^1}{k+1},\qquad z_0=w_0^1,\\
 w_{k-1}^1=\frac{k}{k+1}w_k^1-\sum_jy_{k,j}^1\quad(1\le k\le n),\\
 w_n^0=\frac1{n+1}-z_n,\qquad
 w_k^0=w_{k+1}^0-\sum_jy_{k+1,j}^0+\frac{w_k^1}{k+1}-z_k
 \quad(0\le k<n).
 \end{gathered}
 \label{eq:tt-flow}
\end{equation}
Here \(w,z\) have indices \(0\le k\le n\), and \(y\) has indices
\(1\le k\le n,1\le j\le J,i\in\{0,1\}\).
The last equation adds arrivals from rejecting an ordinary item in state zero
and from rejecting the special item in state one.  The convention is to reject
class zero and accept the special item if no ordinary item remains; neither
convention lowers the optimal reward on any input.

Conversely, a feasible flow is executable: conditional on an ordinary arrival
of class \(j\), accept with probability
\[
 \frac{y_{k,j}^0}{\clp_jw_k^0}\quad\hbox{or}\quad
 \frac{y_{k,j}^1}{[k/(k+1)]\clp_jw_k^1},
\]
and accept a special arrival with probability \(z_k/[w_k^1/(k+1)]\).
Zero denominators correspond to events of probability zero.  Induction in the
order \((n,1),(n,0),(n-1,1),(n-1,0),\ldots\) shows that this implementation
has exactly the prescribed flow.  Conversely, taking conditional acceptance
probabilities of any history-dependent policy respecting the conventions
produces the same flow and reward: conditional on the state, unseen ordinary
values remain iid and the remaining order is uniform.  Thus the feasible
flows form a nonempty compact polytope \(K\), and maximizing reward over
\(K\) gives the optimal online value for each fixed input.  In particular,
\[
 r_*=\sum_{k=0}^nz_k,\qquad
 Y_j=\sum_{k=1}^n(y_{k,j}^0+y_{k,j}^1).
\]

Equal-value class marks can be generated by independent randomization within
an atom and give no information about future items.  To recover the exact
condition \(F(a)^n=c\) from a marked input with ties, replace the special
value by \(a+\eta\), every positive-class value by \(\widetilde v_j+2\eta\), and keep
class zero at zero.  The condition then holds exactly.  Under the same class
samples and order, the prophet and any policy's reward change by at most
\(2\eta\); the same bound holds after maximizing over policies.  Letting
\(\eta\downarrow0\) shows that allowing marked ties does not change the
infimum for this fixed class-probability grid.

\paragraph{Duality gives one input and one common flow.}
Normalize \(\OPT=1\), and set
\[
 x_0=a,\qquad x_\ell=(1-\widetilde q_{\ell-1})\Delta \widetilde v_\ell.
\]
Thus \(x_\ell\ge0\) and \(\sum_{\ell=0}^Jx_\ell=1\).  For a flow \(f\in K\),
its reward is
\[
 R(x,f)=x_0b(f)+\sum_{\ell=1}^Jx_\ell\frac{C_\ell(f)}{1-\widetilde q_{\ell-1}}.
\]
The policy LP maximizes \(\gamma\in\mathbb R\) over \(f\in K\) subject to
\eqref{eq:tt-certificate}; denote its value by \(\Gamma_{n,J}(c)\), with the
chosen grid understood.  Assign nonnegative dual multipliers
\(x_0,\ldots,x_J\) to the normalized layer constraints.  Their contribution
to the objective is
\[
 \gamma+x_0(b-\gamma)+\sum_{\ell=1}^Jx_\ell
       \left(\frac{C_\ell}{1-\widetilde q_{\ell-1}}-\gamma\right)
 =\left(1-\sum_{\ell=0}^Jx_\ell\right)\gamma+R(x,f).
\]
Taking the supremum over free \(\gamma\) forces \(\sum x_\ell=1\).
For fixed \(x\), minimizing over the remaining flow-constraint multipliers
is precisely the usual LP dual of \(\max_{f\in K}R(x,f)\).
Both this LP and the original policy LP are feasible and bounded, with
attained optima.  Full finite-dimensional LP strong duality therefore gives
\begin{equation}
 \begin{split}
 \Gamma_{n,J}(c)&=\min_x\max_{f\in K}R(x,f)
                =\max_{f\in K}\min_xR(x,f),\\
 R(x^*,f)&\le\Gamma_{n,J}(c)\le R(x,f^*)\qquad(x\text{ arbitrary},\ f\in K)
 \end{split}
 \label{eq:tt-duality}
\end{equation}
for some \(x^*,f^*\).  The hard input is
\[
 a=x_0^*,\qquad \widetilde v_0=0,\qquad
 \widetilde v_j=x_0^*+\sum_{\ell=1}^j\frac{x_\ell^*}{1-\widetilde q_{\ell-1}},
 \qquad \Prob(\text{class}=j)=\clp_j.
\]
This input bounds every online algorithm, while the same \(f^*\) supplies
all value-layer lower bounds.  We next order this common flow into two
thresholds without losing any layer guarantee, and then remove the value grid.
This proves the exact finite-count assertion independently of the direct
continuous-curve construction above.

\subsection{Ordering one common flow into two thresholds}
\label{app:tt-order}

\begin{lemma}[Two-threshold ordering]
\label{lem:tt-order}
Every feasible flow can be replaced by a count-based two-threshold policy
satisfying \eqref{eq:tt-order}, with one special boundary, without decreasing
any of \(b,C_1,\ldots,C_J\).
\end{lemma}
\begin{proof}
\emph{Idea.} Among flows that dominate \(f\) on every layer, take one
that maximizes the expected number of observations.  LP duality turns this
choice into a stopping problem with a reward per observation, whose strictly
ordered continuation values force upper-tail acceptance and ordered
thresholds.

Fix the original flow \(f\).  Among all flows \(f'\in K\) satisfying
\(b(f')\ge b(f)\) and \(C_\ell(f')\ge C_\ell(f)\), maximize the expected number
of observations before stopping, including the selected item, and all \(n+1\)
items when none is selected.  If this count is \(S\), then
\[
 \E_{f'}S=\sum_{k=1}^n(w_k^0+w_k^1)+w_0^1.
\]
Each nonterminal visit contributes one observation.  Compactness gives a maximizer.  In each positive
probability state, move the ordinary acceptance mass to the highest quantiles,
keeping its conditional total mass fixed.  If this mass is \(\alpha_{i,k}\),
accept \(U>1-\alpha_{i,k}\), subdividing a class by its uniform quantile if
necessary.  Explicitly,
\[
 \alpha_{0,k}=\frac{\sum_jy_{k,j}^0}{w_k^0},\qquad
 \alpha_{1,k}=\frac{\sum_jy_{k,j}^1}{[k/(k+1)]w_k^1}.
\]
The flow equations depend on ordinary acceptance only through its total
mass in each state; unseen iid values are independent of the rejected class.
Thus all successor flows, \(b\), and \(\E S\) remain unchanged, while every
\(C_\ell\) can only increase.  Call the resulting maximizing flow \(\bar f\).

Strong LP duality for the protected layer constraints supplies nonnegative
\(\mu_0,\ldots,\mu_J\) such that this \emph{same} \(\bar f\) maximizes
\[
 \E_{f'}S+\mu_0b(f')+\sum_{\ell=1}^J\mu_\ell C_\ell(f')
 \quad\text{over }f'\in K.
\]
Indeed, subtracting \(\mu_0b(f)+\sum_{\ell=1}^J\mu_\ell C_\ell(f)\) from this
maximum gives the constrained optimum \(\E_{\bar f}S\); substituting
\(\bar f\) shows that its nonnegative weighted slacks vanish.
This is an auxiliary stopping problem with special value \(\widehat a=\mu_0\),
ordinary values \(\widehat v_0=0\) and
\(\widehat v_j=\mu_0+\sum_{\ell=1}^j\mu_\ell\), and one additional
unit of reward per observation.

Let \(\widehat V_{0,k},\widehat V_{1,k}\) be optimal future rewards in this auxiliary
problem with \(k\) ordinary items and, respectively, no special item or an
unseen special item.  The ordinary distribution is held fixed in these
comparisons.  Rejecting the first ordinary item gives
\(\widehat V_{0,k}\ge1+\widehat V_{0,k-1}\).  Ignoring the special item and running
the ordinary-only policy gives
\(\widehat V_{1,k}\ge\widehat V_{0,k}+1/(k+1)\): the extra observation occurs at least
when the special item arrives first.

For the remaining comparison, independently choose a uniform
\(\binix_{\rm del}\in\{1,\ldots,k\}\), delete the \(\binix_{\rm del}\)-th ordinary
arrival, and run the smaller policy on the retained sequence.  The virtual
policy does not read the deleted value, its position, or \(\binix_{\rm del}\).
If \(R'\) counts ordinary items preceding the special item after deletion,
then for \(r=0,\ldots,k-1\),
\[
 \Prob(R'=r)=\frac1{k+1}
       \left(\frac{k-r}{k}+\frac{r+1}{k}\right)=\frac1k.
\]
Thus the retained sequence has the correct smaller-instance law, independently
of its iid values.  With probability \(1/(k+1)\), the first actual item is
the deleted one, earning an extra observation before the virtual policy can
stop.  Other extra rewards are nonnegative.  Hence
\(\widehat V_{1,k}\ge\widehat V_{1,k-1}+1/(k+1)\).
If the virtual policy selects nothing, continue observing; any mandatory
terminal special selection only adds nonnegative value.  With
\(\widehat V_{0,0}=0\) and \(\widehat V_{1,0}=1+\widehat a\), these comparisons give
\begin{equation}
 \widehat V_{0,k}>\widehat V_{0,k-1},\qquad
 \widehat V_{1,k}>\widehat V_{1,k-1},\qquad
 \widehat V_{1,k}>\widehat V_{0,k}.
 \label{eq:tt-strict-order}
\end{equation}
The first two inequalities hold for \(k\ge1\), the third for \(k\ge0\).
These online comparisons apply to flows, since the observation reward is
a sum of visit probabilities.

At every reachable state, \(\bar f\) uses only actions optimal for the auxiliary dynamic program, or its supported objective could be improved.  The current observation
unit is already earned.  Ordinary acceptance therefore compares
\(\widehat v_j\) with \(\widehat V_{0,k-1}\) or \(\widehat V_{1,k-1}\).
For continuation values \(z<z'\), no quantile can be accepted at \(z'\) and
rejected at \(z\): its auxiliary value would have to be both at least \(z'\)
and at most \(z\).  Combining this fact with the already established upper-tail
form and \eqref{eq:tt-strict-order} proves \eqref{eq:tt-order}, including ties.
Special acceptance compares \(\widehat a\) with the strictly increasing
\(\widehat V_{0,k}\), so only one count can have a randomized special decision.
Fill unreachable states with compatible upper-tail optimal actions; their
inflow remains zero and the strict comparisons ensure compatibility.
\end{proof}

\subsection{Removing the value grid}
\label{app:tt-grid}

Fix \(n,c\) and zero ordinary values at most \(a\).  In each quantile interval
\((\widetilde q_{j-1}^{1/n},\widetilde q_j^{1/n}]\), replace the actual value by its conditional
mean.  Let \(\OPT_{\rm blk}\) be the resulting prophet reward.
For a quantile-threshold policy, its real reward is at least its block-mean
reward.  To see this, fix a candidate's arrival time, all other items, and all
policy coins, leaving only its own \(U\) random.  Whether it is reached and
the special state then do not depend on this \(U\).  Within any class the
accepted set is an upper tail, whose mean value is at least the class mean.
Sum this inequality over candidates.  Special selections agree under the
same quantile samples.

Put \(\Delta=\max_j\log(\widetilde q_j/\widetilde q_{j-1})\).  The ordinary contribution to the
prophet is \(n\int_{c^{1/n}}^1F^{-1}(u)u^{n-1}du\), with an additional
unchanged term \(ac\).  The weight \(u^{n-1}\) varies within a block by a
factor at most \(e^{\Delta(n-1)/n}\).  Therefore
\[
 e^{-\Delta(n-1)/n}\OPT\le\OPT_{\rm blk}\le\OPT.
\]
The first inequality uses the extrema of this weight.  For the second,
condition on all class labels: the expected actual maximum is at least the
maximum of the conditional means.  Apply Lemma~\ref{lem:tt-order} to the
optimal flow in \eqref{eq:tt-duality}.  It follows that
\begin{equation}
 e^{-\Delta(n-1)/n}\Gamma_{n,J}(c)\le \Gamma_n(c)\le\Gamma_{n,J}(c).
 \label{eq:tt-grid-sandwich}
\end{equation}
The right inequality uses the separated hard inputs from
Section~\ref{app:tt-flow}.

As \(\Delta\downarrow0\), take a subsequence along which the \(2n\) ordinary
cutoffs and the coin probability converge and the integer special boundary is fixed.  This
subsequence is chosen independently of the value distribution.  For any
fixed input, couple the quantiles, order, and uniform coins. Almost surely
no quantile equals its limiting cutoff and the boundary coin differs from
its limiting probability, so the selected label eventually agrees.
Rewards are dominated by the integrable prophet maximum.  Dominated
convergence proves that the same limiting count policy guarantees \(\Gamma_n(c)\)
on every input.  This also covers marked profiles whose positive classes
may equal \(a\): the finite layer bounds include them, and the quantile
coupling and domination are unchanged.  No policy can exceed the input's
optimal online value, so
this proves Theorem~\ref{thm:tt-finite}.

\subsection{Alternative formulation without value profiles}
\label{app:tt-value-elimination}

This equivalent formulation is independent of the main proof above.
Fix \(\lambda>0\).  The mark law \(dt\,dq/q\) is fixed, but the values are still
an adversarial choice.  We eliminate this choice by retaining all the layer
inequalities in \eqref{eq:tt-cont-certificate}.
Let \(h(t)\) be survival conditional on the special item not yet arriving,
and \(S_0(t)\) the probability of survival after its rejection.  The
unconditional state-one survival probability is \((1-t)h(t)\).
For absolutely continuous functions impose
\begin{equation}
 \begin{gathered}
 h(0)=1,\quad S_0(0)=0,\quad h,S_0\ge0,\\
 -\lambda h\le h'\le0,\qquad -\lambda S_0\le S_0'\le h
 \quad\text{almost everywhere on }[0,1].
 \end{gathered}
 \label{eq:tt-two-survivors}
\end{equation}
For the mark tail \(q\ge e^{-\ell}\), of intensity \(\ell\), put
\begin{equation}
 \mathcal C_{h,S_0}(\ell)=\int_0^1
 \left[(1-t)\min\{-h'(t),\ell h(t)\}
       +\min\{h(t)-S_0'(t),\ell S_0(t)\}\right]dt.
 \label{eq:tt-survivor-tail}
\end{equation}

\begin{lemma}[A value-free formulation]
\label{lem:tt-value-free}
The same constant \(G(\lambda)\) is given by the convex feasibility problem
\begin{equation}
 \boxed{\quad
 G(\lambda)=\sup\left\{\gamma:\begin{array}{l}
 h,S_0\text{ satisfy }\eqref{eq:tt-two-survivors},\\
 1-S_0(1)\ge\gamma,\\
 \mathcal C_{h,S_0}(\ell)\ge\gamma(1-e^{-\ell})
       \quad(0<\ell\le \lambda)
 \end{array}\right\}\quad}.
 \label{eq:tt-value-free}
\end{equation}
Consequently \(\Gopt\) is the infimum over \(\lambda>0\) of this value.
\end{lemma}
\begin{proof}
\emph{Idea.} Up to reallocation within each state, a time-and-state
policy is determined by its two survival curves \(h\) and \(S_0\).
Allocating each acceptance rate to the highest marks maximizes every tail
simultaneously, so the layer constraints become constraints on
\((h,S_0)\) alone.

For a time-and-state policy, let \(\rate_1\) be the ordinary acceptance rate
conditional on the special item being unseen, \(\rate_0\) the unconditional
ordinary acceptance rate in state zero, and \(z\) the special acceptance
density.  Its flows obey
\[
 h'=-\rate_1,\quad S_0'=h-z-\rate_0,\qquad
 0\le \rate_1\le \lambda h,\quad0\le \rate_0\le \lambda S_0,\quad0\le z\le h.
\]
The unconditional state-one ordinary rate is \((1-t)\rate_1\).
At each time and state, allocating a fixed acceptance rate to the highest
marks preserves the flow and maximizes every upper-tail selection probability
simultaneously.  The tail rates become
\((1-t)\min\{\rate_1,\ell h\}\) and \(\min\{\rate_0,\ell S_0\}\).

Hold \(h,S_0\) fixed and increase \(\rate_0\) to its largest feasible value:
\[
 \rate_0=\min\{\lambda S_0,h-S_0'\},\qquad z=(h-S_0'-\lambda S_0)_+.
\]
Their sum is unchanged, so the states and the baseline selection probability
\(b=1-S_0(1)\) are unchanged; all ordinary tails improve.
The bounds on \(\rate_0,z\) are equivalent to \(-\lambda S_0\le S_0'\le h\).
Since \(\ell\le \lambda\), the new state-zero tail rate is
\(\min\{h-S_0',\ell S_0\}\).
Thus every common curve guarantee is feasible in \eqref{eq:tt-value-free},
whose supremum is at least \(G(\lambda)\) by \eqref{eq:tt-common-value}.

Conversely, a feasible pair has \(h(t)\ge e^{-\lambda t}>0\).
Accept ordinary marks above \(\exp(h'/h)\) in state one and, when
\(S_0>0\), above
\[
 \exp\!\left[-\min\left\{\lambda,\frac{h-S_0'}{S_0}\right\}\right]
\]
in state zero.  Accept the special item with probability
\((h-S_0'-\lambda S_0)_+/h\in[0,1]\); this follows from
\(0\le h-S_0'\le h+\lambda S_0\).
Choose any ordinary action where \(S_0=0\), and arbitrary versions on null
time sets.  A nonnegative absolutely continuous function has derivative zero
almost everywhere on its zero set, so this convention is consistent.
These measurable rules use no future information and reproduce the stated
flow.  Their ordinary rate coefficients are bounded by \(\lambda\), so the forward
equations uniquely recover \(h,S_0\).

The total survival probability starts at one and satisfies
\[
 ((1-t)h+S_0)'=-(1-t)\rate_1-\rate_0-z\le0.
\]
It is nonnegative by construction, so it remains in \([0,1]\) without
another constraint.  Hence \(b=1-S_0(1)\) and
\(C(e^{-\ell})=\mathcal C_{h,S_0}(\ell)\).
Equation~\eqref{eq:tt-cont-certificate} now proves the same guarantee
\(\gamma\) for every value profile; the linear layer identity applies
equally to these randomized time-and-state rules.  Such a guarantee cannot exceed
\(G(\lambda)\), proving equality.  Finally, each minimum in
\eqref{eq:tt-survivor-tail} is concave in the functions and derivatives;
all other constraints are linear.  Thus the feasible set is convex.
\end{proof}

\begin{remark}[Ordering]
This eliminates values, not the requirement to protect every value layer.
The reconstructed policy need not have ordered opening times or a single
special boundary.
Nevertheless, by Lemma~\ref{lem:tt-direct-common}, continuous ordered
two-threshold policies have the same optimal value.
\end{remark}

Only two time functions remain in \eqref{eq:tt-value-free}; no value profile
or continuation-value trajectory is an optimization variable.  However, concavity of
both \(\mathcal C_{h,S_0}(\ell)\) and \(1-e^{-\ell}\) does not compare them
between endpoints.  A finite scalar characterization still requires structure
of the active tail constraints.  In the finite-count refinement, fixed class probabilities give
the value LP in \eqref{eq:tt-duality}, but do not alone imply a unique
worst value vector or a uniform bound on its number of active layers.

\paragraph{Direct probability-flow certificates.}
The value-free formulation also gives finite LP lower certificates without
passing through a large finite item count.  Choose a time grid
\(0=t_0<\cdots<t_K=1\), and interpolate \(h,S_0\) linearly between their
node values.  Their derivatives are constant in each bin, so checking
\eqref{eq:tt-two-survivors} at both bin endpoints suffices throughout it.
For tail intensities \(0=\ell_0<\cdots<\ell_J=\lambda\), introduce nonnegative
variables \(u_{j,k},w_{j,k}\) for \(0\le j<K\), \(1\le k\le J\), constrained
on time bin \(j\) by
\[
 \begin{aligned}
 u_{j,k}&\le-h',& u_{j,k}&\le\ell_k h(t_{j+1}),\\
 w_{j,k}&\le h(t_{j+1})-S_0',&
 w_{j,k}&\le\ell_k S_0(t_j),\quad
 w_{j,k}\le\ell_k S_0(t_{j+1}).
 \end{aligned}
\]
Since \(h\) is nonincreasing and \(S_0\) is affine on the bin, these
variables bound the two minima in \eqref{eq:tt-survivor-tail} from below.
Consequently the linear constraints
\[
 \sum_{j=0}^{K-1}(t_{j+1}-t_j)
 \left[\left(1-\frac{t_j+t_{j+1}}2\right)u_{j,k}+w_{j,k}\right]
 \ge\gamma(1-e^{-\ell_k}),\qquad 1-S_0(1)\ge\gamma
\]
certify every sampled tail, for the same interpolated functions.

To cover the gaps, set \(\delta=\max_k(\ell_{k+1}-\ell_k)\) and
\(r_\delta=(1-e^{-\delta})/\delta\).
Concavity puts \(\mathcal C_{h,S_0}\) above the chords of its sampled
values.  The chord slope of \(f(\ell)=1-e^{-\ell}\) on an interval
\([b,b+\omega]\), \(\omega\le\delta\), is
\(e^{-b}(1-e^{-\omega})/\omega\ge r_\delta f'(\ell)\) throughout that interval.
Integration from zero shows that the chord interpolation of \(f\) is at
least \(r_\delta f\).  Thus any feasible LP solution with \(\gamma\ge0\)
proves the continuous lower bound
\begin{equation}
 G(\lambda)\ge r_\delta\gamma.
 \label{eq:tt-direct-flow-lower}
\end{equation}
All node constraints and objective bounds must be checked with exact or
outward-rounded arithmetic.  No time-mesh error is subtracted: the
interpolated functions themselves are feasible.  A coarse mesh can still
give a substantially suboptimal bound; convergence rates are not asserted.

\section{Tightness of single-threshold policies}
\label{app:single-tight}

In the constant-special-item model of Section~\ref{sec:constant-special-item},
a single-threshold policy uses one ordinary opening curve in both states of
Definition~\ref{def:two-threshold}. To give its sharp constant, replace
\(\Gamma\) by a trial value \(g\) in \eqref{eq:basic-functions}--\eqref{eq:special-threshold}.
Write \(s=T_*(c)\) and \(\Delta(c,g)=r_c(c;s)-gc\). Ordinary calibration
and the special equality, \eqref{eq:ordinary-calibration} and
\eqref{eq:special-tight}, give
\[
 r_c(q;s)=gq+\Delta(c,g),\qquad r_c^*(s)=gc .
\]
Thus the lower bound on every ordinary rank is equivalent to a single
inequality. Define its best feasible parameter by
\begin{equation}\label{eq:c-single-ratio}
 \Gamma_{\mathrm s}=\max\{g\in[1/4,\sqrt3-1]:
                  \Delta(c,g)\ge0\text{ for every }0<c\le1\}.
\end{equation}
The \(\Gamma\) in Theorem~\ref{thm:main} is a certified feasible choice of \(g\).

Feasibility gives a lower bound for the prescribed curve. To prove tightness,
we construct a value profile at a binding parameter on which the curve
earns exactly \(\Gamma_{\mathrm s}\OPT\) in the limit and is optimal
among preassigned rules.

\begin{theorem}\label{thm:c-single-tight}
In the bounded sparse regime \eqref{eq:original-assumptions}, the optimal
uniform asymptotic ratio of single-threshold policies is \(\Gamma_{\mathrm s}\).
The openings \eqref{eq:ordinary-threshold}--\eqref{eq:special-threshold}
attain it asymptotically with \(g=\Gamma_{\mathrm s}\). The upper bound
has the following uniform meaning. For every \(\eta>0\) there exist fixed
\(L,H<\infty\) and a sequence satisfying \eqref{eq:original-assumptions}
on which the supremum of the preassigned rules' ratios has limit superior
at most \(\Gamma_{\mathrm s}+\eta\). Such a rule may use the current item's identity,
value and clock, with independent activation coins. Its tests are fixed
before play and cannot depend on arrival position or past observations.
\end{theorem}

Section~\ref{sec:original-transfer} applies the ordinary opening curve to BPS atoms
after rounding. Here we apply it directly to the original rank \(q=U^n\)
in \eqref{eq:tt-quantile}, so the two implementations can differ at finite \(n\).

The lower bound follows from the coefficient identities above. Indeed, for
\(c=F(1)^n\), \eqref{eq:tt-fixed-transfer} transfers the same curve and
loses at most the factor \(F(1)\ge1-L/n\), with the same prophet reward.
For \(c=1\) the special item alone gives the guarantee.

\paragraph{A binding parameter.}
Write \(\lambda=-\log c\), \(t_0=T(c)\), and \(S(t)=e^{-\Haz_c(t)}\).
Throughout the parameter band, \(d=1/g-1>4/11\) and
\(I=\int_0^1dq/D(q)<999/1000\).\footnote{Use the 16-panel trapezoid
upper sum for the convex function \(1/D\). At its nodes replace \(d\) by
\(4/11\) and \(-\log q\) by \(\sum_{i=1}^8(1-q)^i/i\), interpreting the
term multiplied by \(q=0\) as zero. The resulting rational upper sum is
less than \(999/1000\).} Lemma~\ref{lem:special-feasibility} then gives
\(t_0<s<1\) for \(0<c<1\). By \eqref{eq:boundary-slack-function},
\(\Delta\) has the sign of \(d e^{\lambda(1-t_0)}/D(c)-s\), positive
uniformly as \(c\downarrow0\). For \(g=1/4\), \(t_0\le1/3\),
\(d e^{\lambda(1-t_0)}\ge d+c\lambda=D(c)-c\), and
\eqref{eq:special-boundary} gives \(1-s\ge c/D(c)\). Thus the feasible
set is nonempty. Continuity gives its maximum, including at \(c=1\),
where \(\Delta(1,g)=1-g^2/2-g\).
If \(g=\Gamma_{\mathrm s}<\sqrt3-1\), compactness now gives an interior
\(c\) with \(\Delta=\partial_c\Delta=0\), since strict positivity on the
remaining compact interval would persist for a larger \(g\).

\paragraph{An input supporting the opening curve.}
Fix such a contact and use the auxiliary arrivals of
Section~\ref{app:tt-poisson}, with ordinary intensity \(dt\,dq/q\) and
special value one. Put \(h=1-s,\ k=s-t_0,\ B(t)=(1-e^{-\lambda t})/\lambda\).
Choose
\[
 M=1/B(h),\quad z=M/\lambda+(1-M/\lambda)B(h)/h,\quad
 b=MB(k)+e^{-\lambda k}(s+hz),\quad m=gD(c)(M-\lambda b).
\]
We verify \(b>z>1\) below. Since \(b<M/\lambda\) (both \(z\) and \(1\)
are smaller than \(M/\lambda\)), \(m>0\). Use ordinary values
\[
 v(q)=b+\frac m g\int_c^q\frac{dx}{D(x)^2}
\]
and a rare high value of limiting expected reward rate \(m\), realized by
finite inputs below. Integration using \(D'(q)=-\log q\) gives
\(m+\int_c^1 v(q)\,dq/q=M\). Thus accepting every ordinary arrival for the
last \(h\) units of time gives ordinary-only reward \(MB(h)=1\), precisely
the special value at the proposed opening.

For any special opening \(u\), put \(w_u(t)=1-(t-u)_+\), the probability
that the special time lies outside \([u,t)\). With no earlier ordinary
activation, let \(y_u(t)\) be the optimal expected reward earned from
\(t\) onward, counting zero if the special item already stopped play.
Its dynamic program is
\begin{equation}\label{eq:c-single-dp}
 -y_u'(t)=\mathbf1_{\{t\ge u\}}+w_u(t)m+
   \int_c^1\bigl(w_u(t)v(q)-y_u(t)\bigr)_+\,\frac{dq}{q},
 \qquad y_u(1)=0 .
\end{equation}
Indeed the special reward has density \(\mathbf1_{\{t\ge u\}}\) before
any ordinary activation. Activating an ordinary mark replaces continuation
\(y_u(t)\) by \(w_u(t)v(q)\). Maximizing this gain gives the positive part.

For \(u\le s\), accepting all ordinary marks on \([s,1]\) solves
\eqref{eq:c-single-dp}. To verify this, the linear equation for full
acceptance gives, with \(\tau=1-t\),
\[
 \frac{y_u(t)}{w_u(t)}
 =\frac{uMB(\tau)+\tau Z(\tau)}{u+\tau},\qquad
 Z(\tau)=M/\lambda+(1-M/\lambda)B(\tau)/\tau .
\]
Both entries are at most \(b\), since \(MB(\tau)\le1\) and the decrease
of \(B(\tau)/\tau\) gives \(Z(\tau)\le Z(h)=z\). Endpoints are
read by continuity. For \(u=s\) this gives \(y_s(s)=s+hz\). Back to \(t_0\),
full acceptance gives \(y_s(t)=MB(s-t)+e^{-\lambda(s-t)}y_s(s)\le b\),
with equality at \(t_0\). Earlier, setting \(y_s(T(q))=v(q)\) solves
the same dynamic program because
\[
 -y_s'(T(q))=\frac{m}{gD(q)}
 =m+\int_q^1(v(x)-v(q))\,\frac{dx}{x}.
\]
The last identity follows by differentiation and equality at \(q=1\).
Thus at \(u=s\) the optimal ordinary openings are exactly \(T(q)\).

To optimize \(u\), fix an ordinary rule \(\pi\) and let \(V(t)\) and \(S_\pi(t)\)
be its ordinary-only continuation reward and survival probability.
Delaying the opening past \(u\) exchanges one unit of special reward for
\(V(u)\), so the reward derivative is \(S_\pi(u)(V(u)-1)\) almost
everywhere. For \(t\ge s\) even the optimal ordinary-only reward is
\(MB(1-t)\le1\), as full acceptance verifies its dynamic program.
Thus an opening \(u\ge s\) can be moved back to \(s\). For \(u<s\),
first take the optimal full-acceptance tail just proved. It gives \(V(s)=1\),
and \(V(t)\ge1\) for \(t<s\), since both an intervening accepted value
and the continuation at \(s\) are worth at least one. This time the
opening can be moved forward to \(s\). The prescribed curve and special
opening are therefore jointly optimal.

\paragraph{Passage to bounded sparse inputs.}
At contact the coefficient identity gives
\(\ALG_{\rm P}-g\OPT=M\Delta(c,g)=0\), including the rare term
\(m(r_c(1;s)-g)\). If \(g=\sqrt3-1\), the endpoint case needs only
the special item and the rare term \(m=1/g\). The best reward at opening
\(u\) is \(m[1-(1-u)^2/2]+1-u\). Maximizing and dividing by \(1+m\)
again gives \(g\).

Given \(\eta>0\), replace the rare term by a Poisson class of rate
\(\varepsilon\) and value \(m/\varepsilon\). Its contribution to
\eqref{eq:c-single-dp} is \((w_um-\varepsilon y)_+\le w_um\) for \(y\ge0\).
The prophet tends to \(c+\int_c^1v(q)\,dq+m\) (to \(1+m\) at the endpoint).
Thus some fixed \(\varepsilon>0\) gives ratio at most \(g+\eta/2\).
An opening is an optimal response for the special item. Indeed \(V(t_2)>1\) implies
\(V(t_1)>1\) for \(t_1<t_2\), since all positive marks pay at least one
and there is positive probability of no intervening mark. Its best response
accepts whenever \(V(t)\le1\).

Finally split the positive process of rate \(R=\lambda+\varepsilon\)
uniformly among \(n\) ordinary identities (take \(\lambda=0\) at the
endpoint). Their Poisson labels are independent uniform marks, so
identity-specific activations average to one ordinary rule. Replace each
label's process by one IID item, positive with probability \(R/n\) and
with the same conditional mark law. Couple counts of one with identical
clocks and marks. The total probability of a discrepancy is at most
\(n(R/n)^2\), by the Bernoulli--Poisson total variation bound. Zeros can
be rejected, and values are bounded for fixed \(\varepsilon\). Hence the
ratio is at most \(g+\eta\) for all sufficiently large \(n\), uniformly
over the preassigned rules, even if chosen for the input. Each sequence
satisfies \eqref{eq:original-assumptions} with fixed bounds. This proves
Theorem~\ref{thm:c-single-tight}.

\paragraph{The contact inequality \(b>z\).}
Here are the details of the sign used above. Write \(B=B(h)\) and
\((J,K)=\int_0^h(t,t^2)e^{-\lambda t}\,dt\). Subtracting the two binding
constraints \eqref{eq:ordinary-boundary}--\eqref{eq:special-boundary}
gives \(e^{\lambda k}=1+\lambda J\), while the special equality gives
\(D(c)e^{-\lambda k}B=c\). Hence, for \(x=\lambda h\),
\[
 d=\frac{c(1-h)\lambda}{e^x-1},\qquad
 h\le 1-\frac{32}{33}(e^x-1),\qquad 0<x<3/4 ,
\]
since \(c\lambda\le 1/e<3/8\). At fixed \(g\),
\(\partial_c S(t)=S(t)(t-t_0)_+/c\). Differentiating
\(\int_s^1S=gc\) gives \(c\,\partial_c s=(k-1)B+J\). Differentiating
\(\Delta=r_c(1;s)-g\) and multiplying by \(c/S(s)\) gives
\[
 0=(J-k)/\lambda+k(B-J)+J-K+B[(k-1)B+J].
\]
Let \(U,V,W\) be the moments of orders \(0,1,2\) of \(e^{-xr}\,dr\)
on \([0,1]\) and \(Q=U-V\). If \(b\le z\), substitution gives
\(\lambda JB\le(1-h)(h-B)\), or \(h\le Q/(Q+UV)\), since \(1-U=xQ\).
Using \(k=\log(1+\lambda J)/\lambda\le J\) and
\((J-k)/\lambda\le J^2/2\) in the last display and dividing by \(h^2\)
would give
\[
 0\le V-U^2+h(2VU-W)+h^2(VU^2-V^2/2).
\]
For completeness, the following finite rational comparison proves strict
negativity. Divide \([0,3/4]\) into 96 equal intervals \([a,b']\).
For each moment use upper and lower bounds \(U_+,U_-\), and likewise for
\(V,W,Q\), by integrating the fourth Taylor polynomial of \(e^{-ar}\)
and the fifth of \(e^{-b'r}\) against its weight (use \(1-r\) for \(Q\)).
Set \(\bar h=\min\{Q_+/(Q_++U_-V_-),\,1-\frac{32}{33}(a+a^2/2+a^3/6)\}\).
Intervals with \(\bar h\le0\) are infeasible. On the others, \(h\le \bar h\) and
both coefficients of positive powers of \(h\) are nonnegative
(\(U>1/2,\ W\le V\le1/2\)). The following rational upper bound on the
right-hand side is less than \(-3/1000\) on each remaining interval:
\[
 V_+-U_-^2+\bar h(2V_+U_+-W_-)+\bar h^2(V_+U_+^2-V_-^2/2).
\]
Indeed the rational expression is largest on \([46/128,47/128]\) among
the 92 retained intervals, using just \(\int_0^1 r^j\,dr=1/(j+1)\).
This proves \(b>z\), and \(z>1\) follows from \(M/\lambda>1\) and \(B<h\).

To locate the decimal, take \(c=0.6501423221,\ g=0.72228181115\).
Substitution in \eqref{eq:ordinary-boundary} and in the supporting profile
gives \(b>1.43,\ 1<z<1.41,\ m>1.21,\ \Delta(c,g)<-7\cdot10^{-12}\).
For the sole integral \(t_0\), composite Simpson quadrature with 2048
equal subintervals has error at most \(1000(1-c)^5/(180\cdot2048^4)\),
by differentiating \(1/D\) four times on \([c,1]\).
The same optimality argument gives \(\ALG_{\rm P}-g\OPT=M\Delta(c,g)<0\)
on this input. The preceding approximation preserves this strict gap for
sufficiently small \(\varepsilon\) and then sufficiently large \(n\).
Together with the certified \(\Gamma\) in Theorem~\ref{thm:main},
this places \(\Gamma_{\mathrm s}\) between \(0.72228181114\) and \(0.72228181115\).

\section*{Declaration on the Use of AI}
We used OpenAI's GPT-6 Astra to assist with the mathematical analysis. We used both
GPT-6 Astra and GPT-6.3 Astra to refine the exposition, check the consistency of our notation,
and format the manuscript in LaTeX. We take full responsibility for the
content of this paper, including all mathematical statements, proofs,
calculations, and citations.

\bibliographystyle{alpha}
\bibliography{local}

\end{document}